\pdfoutput=1
\documentclass[letterpaper,twocolumn,10pt]{article}
\usepackage{float}
\usepackage{usenix2019_v3}

\usepackage{amsmath}
\usepackage{amssymb}
\usepackage{booktabs}
\usepackage{multirow}
\usepackage{graphicx}
\usepackage{tikz}
\usepackage{xspace}
\usepackage{algorithm}
\usepackage{algpseudocode}

\hypersetup{
  pdftitle={Ferry: Coordinated Expert Movement in Lossless Batched MoE Offloading},
  pdfauthor={Lingtao Tang, Tiancheng Fei, Gaoqiang Ji, Di Wang, Yulong Zhao, Lufei Zhang, Shengyun Liu, Zuoning Chen}
}

\newcommand{\sys}{Ferry\xspace}
\newcommand{\warp}{WARP\xspace}
\newcommand{\warpdepth}{\warp{} depth selector\xspace}
\newcommand{\ladl}{LADL\xspace}
\newcommand{\ladld}{LADL\textsubscript{D}\xspace}
\newcommand{\ladldg}{LADL\textsubscript{DG}\xspace}
\newcommand{\lcet}{LCET\xspace}

\DeclareMathAlphabet{\mathbfit}{OT1}{ptm}{b}{it}

\newcommand{\para}[1]{\smallskip\noindent\textbf{#1}\hspace{0.5em}}

\newcommand{\circnum}[1]{\tikz[baseline=(n.base)]\node[circle,fill=black!85,
  text=white,inner sep=0.7pt,font=\sffamily\bfseries\scriptsize](n){#1};}

\newcommand{\LambdaMain}{0.6}
\newcommand{\TeQwenLcetTable}{0.274}
\newcommand{\DecodeTimeSmemLo}{0.051}
\newcommand{\DecodeTimeSmemHi}{0.061}
\newcommand{\DecodeTimeHbmLo}{0.126}
\newcommand{\DecodeTimeHbmHi}{0.130}
\newcommand{\DecodeStepRatioLo}{2.1}
\newcommand{\DecodeStepRatioHi}{2.5}
\newcommand{\DecodeStepRatioRange}{\DecodeStepRatioLo--\DecodeStepRatioHi}
\newcommand{\QwenActiveBfour}{27.9}
\newcommand{\QwenActiveBeight}{47.6}
\newcommand{\QwenHtwodemandBfourCthirtytwo}{9.7}
\newcommand{\QwenFullPredictionBfour}{11.5}
\newcommand{\QwenSweepDepthRawBfour}{2.01}
\newcommand{\QwenSweepDepthLcetBfour}{3.00}
\newcommand{\LadlSpeedupBfourCthirtytwo}{1.27}
\newcommand{\PredFullPrecision}{91.6}
\newcommand{\PredStagedPrecision}{80}

\begin{document}
\date{}

\title{\Large \bf \sys: Coordinated Expert Movement in Lossless Batched MoE Offloading}

\author{
{\rm Lingtao Tang\textsuperscript{1}\quad Tiancheng Fei\textsuperscript{1}\quad Gaoqiang Ji\textsuperscript{1}\quad Di Wang\textsuperscript{1}}\\[2pt]
{\rm Yulong Zhao\textsuperscript{1}\quad Lufei Zhang\textsuperscript{1,$\ast$}\quad Shengyun Liu\textsuperscript{2}\quad Zuoning Chen\textsuperscript{3}}\\[7pt]
{\normalsize\itshape \textsuperscript{1}State Key Laboratory of Mathematical Engineering and Advanced Computing}\\
{\normalsize\itshape \textsuperscript{2}Shanghai Jiao Tong University}\\
{\normalsize\itshape \textsuperscript{3}National Research Center of Parallel Computer Engineering and Technology}
}

\maketitle

\begingroup
\makeatletter
\def\@makefntext#1{\noindent\raggedright#1}
\def\@thefnmark{}
\@footnotetext{\textsuperscript{$\ast$}Corresponding author.}
\@footnotetext{Email: Lingtao~Tang~(tangbdy@gmail.com), Lufei~Zhang~(zhanglf04@126.com).}
\makeatother
\endgroup

\begin{abstract}
Batching amortizes weight transfers when offloading dense LLMs, yet it can
backfire for mixture-of-experts (MoE) models. Because requests in a batch
can activate different experts, a larger batch may require more experts
than the GPU cache can hold and more PCIe transfers than computation can
hide. Addressing these bottlenecks in isolation falls short: better caching
leaves fewer reliable prefetch candidates, while shorter transfers allow
more prefetches to fit within the compute--transfer overlap window.
We present \sys, a lossless MoE offloading system that coordinates expert
movement to minimize exposed transfer time. Built on an expert activation
predictor and a shared GPU frame pool, \sys integrates three components:
(1) a lookahead cache that combines decayed access history with next-step
forecasts to retain experts with high near-term demand; (2) a window-aware
prefetcher that measures the overlap window online and adjusts prefetch depth
to maximize expected latency savings; and (3) an expert transport pipeline that
overlaps transfers of losslessly compressed weights with GPU decompression.
Across Switch-large-128,
Qwen3-30B-A3B, and Mixtral-8x7B on RTX~4090D and A40 at batch sizes 1--32,
\sys achieves 1.18--2.95$\times$ the decode throughput of the fastest baseline
among vLLM, llama.cpp, DeepSpeed, MoE-Infinity, and Diff-MoE, and reduces time
to first token by 34.0\% on average relative to the lowest-latency baseline.
\end{abstract}

\section{Introduction}
\label{sec:intro}

Mixture-of-experts (MoE) models increase capacity while activating only a
subset of experts~\cite{switchtransformers,mixtral,qwen3}.
Each token in Qwen3-30B-A3B activates just eight of 128 experts per layer,
yet the model's expert weights occupy 54\,GB in BF16, exceeding the memory of
both a 24\,GB consumer GPU (RTX 4090D) and a 48\,GB data center GPU (A40).
Expert offloading keeps expert weights in host memory and transfers them to
the GPU over PCIe as needed~\cite{moeinfinity,promoe}.
Quantization shortens these transfers~\cite{mixtraloffloading,moeapex,fate}
but changes weight values,
which can flip answers to individual questions even
when aggregate benchmark accuracy is nearly unchanged~\cite{accuracynotall};
the degradation grows at lower bit widths and on harder reasoning
tasks~\cite{quanthurtsreasoning}.
We focus on lossless offloading to preserve the model as released.
When a needed expert is absent from the GPU, fetching its weights on
demand can stall decoding. In our Qwen3 measurements, these transfers
account for about 80\% of Transformer-block execution time
(\S\ref{sec:obs-compress}).

Batching can make this bottleneck worse.
In a dense model, fetching a layer's weights from host memory
serves the entire batch. In MoE offloading, however, each additional
request may activate different experts, expanding the active expert set.
Once this set exceeds GPU cache capacity, the layer must fetch more
expert weights over PCIe. These transfers can overlap with concurrent
compute kernels, forming an \emph{overlap window}. With larger batches,
however, transfer time often grows faster than this window, stalling decoding
(\S\ref{sec:obs}). In llama.cpp, for example, increasing the batch size
from 1 to 8 cuts Qwen3 decode throughput by more than half
(\S\ref{sec:eval-e2e}).

Reducing these stalls requires minimizing the transfer time not hidden by
computation, which we call a layer's \emph{exposed transfer time}
(\S\ref{sec:model}). Three decisions shape it.
\emph{Caching} avoids transfers by retaining expert weights for reuse
across decoding steps. \emph{Prefetching} starts selected transfers
early so they can overlap with computation. \emph{Transport} sets the
weight format for PCIe transfers, determining both the bytes sent per
expert and GPU decompression cost.

Integrated prefetching and caching is a classic file-system
problem~\cite{informedprefetch,integratedprefetch}. In MoE offloading,
the prefetcher must anticipate which experts a batch will use, and the
weight format determines how many experts fit in the overlap window. AdapMoE and
MoE-APEX prefetch further ahead when the predicted experts for the next
layer are already cached~\cite{adapmoe,moeapex}. MoE-CORE coordinates
expert residency with transfer scheduling~\cite{moecore}, and SpecMD
compares combinations of caching and prefetching policies~\cite{specmd}.
None of these studies evaluates batched decoding, and AdapMoE and
MoE-APEX skip experts or load them at reduced precision.
Diff-MoE~\cite{diffmoe} targets batched decoding but fixes the prefetch
depth for each batch size and transfers uncompressed weights.
Other systems use lossless compression at different points in the memory
hierarchy. ZipMoE~\cite{zipmoe} stores compressed expert weights on SSD
to reduce read traffic on unified-memory devices. FluxMoE~\cite{fluxmoe}
stores some experts compressed on the GPU while fetching
others uncompressed from the host over PCIe. These designs leave open how the
benefit of prefetching varies with cache policy and transfer format.

To our knowledge, this is the first systematic study of these
interactions in batched, lossless MoE offloading. Our ablations show
that caching and compression can have opposite effects on the throughput
gain from prefetching (\S\ref{sec:eval-ablation}).
\emph{Caching diminishes the benefit of prefetching.} A cache that
retains frequently reused experts leaves fewer candidates to prefetch,
and predictions for the remaining experts are less precise. On Qwen3
at batch size~8, adding prefetching raises decode throughput by 66\%
with LRU but by only 5\% with our cache (\S\ref{sec:ladl}).
\emph{Compression can amplify the benefit of prefetching.} Shorter
transfers allow more experts to be prefetched within the same overlap
window. On Qwen3 at batch size~4, compression raises the best fixed
prefetch depth from two to three experts. Prefetching then improves
throughput by 26\%, up from 19\% with uncompressed weights. A prefetcher
must therefore consider both prediction precision after cache filtering
and per-expert transfer time.

\begin{figure}[t]
\centering
\includegraphics[width=\columnwidth]{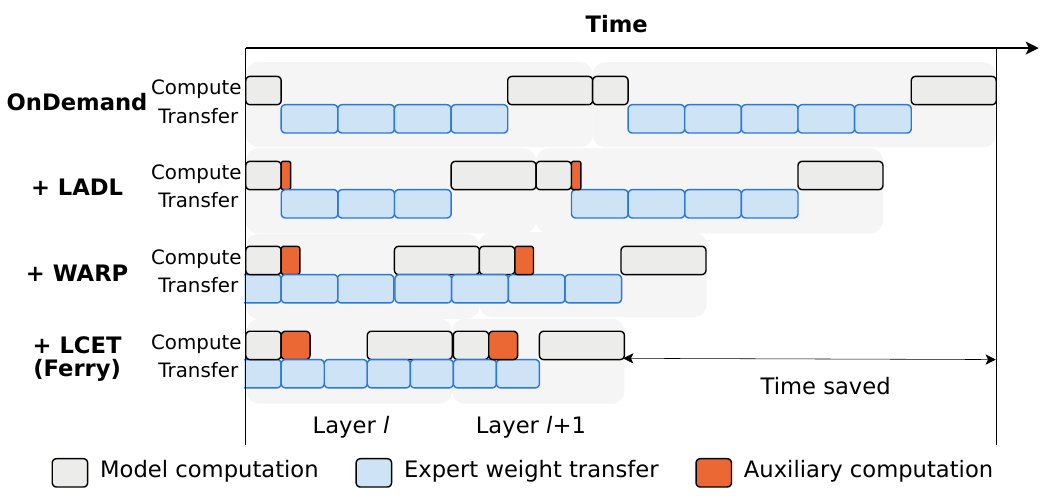}
\setlength{\abovecaptionskip}{0pt}
\caption{Avoiding, hiding, and shortening expert transfers.}
\label{fig:intro-timeline}
\end{figure}

We apply these findings in \sys, an MoE offloading system that keeps
the router's expert selections, restores weights bit for bit, and
coordinates caching, prefetching, and transport to reduce exposed transfer
time (Figure~\ref{fig:intro-timeline}).

\para{Avoiding transfers.}
When a batch activates more experts than fit in a layer's cache,
admitting every miss can evict experts needed later in the same step.
In Qwen3 trace replay with 32 slots per layer, LRU's cache hit rate
falls below 0.01\% at batch size~8.
Serving resident experts first~\cite{mixtraloffloading} prevents these
intra-step evictions and raises the cache hit rate to 41.7\%.
Admitting every miss can still displace experts needed in later steps,
which helps explain the gap to the offline optimum of 64.2\%
(\S\ref{sec:obs-cache}).
\emph{Lookahead Decayed LFU caching (\ladl)} therefore decouples fetching
from retention: missed experts are loaded into transient frames, and \ladl
updates each layer's cache once per step from decayed scores and a
next-step forecast (\S\ref{sec:ladl}).

\para{Hiding transfers.}
A high-confidence prediction may identify an expert that \ladl already
retains. \emph{Window-Aware Rank-Prioritized Prefetching (\warp)} ranks
predicted experts by batch-wide votes and confidence, then skips those
already cached. The time available to prefetch the remaining experts
varies with the model, hardware, and batch size. \warp therefore measures
this overlap window and the per-expert transfer time online to set its
prefetch depth without offline profiling or manual tuning.
It prefetches beyond the window only when the expected saving outweighs
the delay it adds to on-demand fetches. On Qwen3 and Mixtral, \warp matches the
block latency of the best fixed depth with both raw and compressed weights
(\S\ref{sec:warp}, \S\ref{sec:eval-prefetch}).

\para{Shortening transfers.}
Lossless compression can shorten both the transfers that \warp schedules
and subsequent on-demand fetches. Encoding the exponents of Qwen3's BF16
expert weights reduces their size to about 69\% of the original
(Table~\ref{tab:compression-cost}).
\emph{Lossless Compressed Expert Transport (\lcet)} sends the compressed
weights over PCIe and reconstructs them on the GPU using a layer-shared
lookup table. When fetching several experts
in succession, it overlaps each expert's decompression with the next
expert's PCIe transfer. Only the final decompression remains exposed, so
its cost is amortized across the experts fetched together
(\S\ref{sec:lcet}).

\begin{samepage}
We make three contributions.
\begin{itemize}
\item We study batched, lossless MoE offloading, show that caching,
  prefetching, and compressed transport interact asymmetrically, and
  model exposed transfer time to explain these interactions
  (\S\ref{sec:motivation}, \S\ref{sec:model}, \S\ref{sec:eval-ablation}).
\item We present \sys, an MoE offloading system that coordinates caching
  (\ladl), prefetching (\warp), and compressed transport
  (\lcet) to reduce exposed transfer time in batched MoE inference
  (\S\ref{sec:overview}--\ref{sec:lcet}).
\item We implement \sys on FasterTransformer and evaluate it on three MoE
  models and two GPUs at batch sizes 1--32. Across 30 configurations, \sys
  delivers 1.18--2.95$\times$ the fastest baseline's decode throughput
  and reduces time to first token
  by 34.0\% on average relative to the lowest-latency baseline
  (\S\ref{sec:eval-e2e}).
\end{itemize}
\end{samepage}

\section{Background and Motivation}
\label{sec:motivation}

\subsection{MoE Inference with Expert Offloading}
\label{sec:bg}

A mixture-of-experts (MoE) layer routes each token to its top-$k$ expert
feed-forward networks and combines their outputs using routing weights.
After prefill, each decoding step generates one token per request.
Across a batch, requests routed to the same expert share its weights,
whereas requests routed to different experts expand the layer's active set.

\begin{figure}[t]
\centering
\setlength{\abovecaptionskip}{4pt}
\includegraphics[width=\columnwidth]{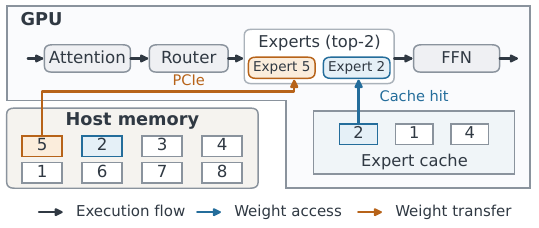}\par
\nointerlineskip
\caption{MoE inference with expert offloading.}
\label{fig:hierarchy}
\end{figure}

With expert offloading, non-expert weights stay on the GPU, while expert weights reside
in host memory with a subset cached in GPU memory for cross-step reuse. In
Figure~\ref{fig:hierarchy}, expert 2 is cached and expert 5 must cross PCIe.
Routing determines the active set, and uncached weights must arrive before the
corresponding expert computation.

We chose the three models in Table~\ref{tab:models} to study how expert
size and routing shape the cost of offloading as batch size grows.
Switch routes each token to just one of 128 medium-sized experts.
Mixtral has only eight large experts per layer, and each token activates
a quarter of them, so even a moderate batch can use nearly all eight.
Qwen3 illustrates a fine-grained MoE design in which each token activates
eight of 128 small experts. As requests select different experts, the
batch's active set can outgrow the GPU cache, and the resulting weight
transfers can reduce decode throughput.

\begin{table}[t]
\centering\small
\setlength{\tabcolsep}{4pt}
\begin{tabular}{lrrrr}
\toprule
Model & MoE layers & Experts & Top-$k$ & Expert size \\
\midrule
Switch-large-128 & 24        & 128 & 1 & 16\,MB \\
Qwen3-30B-A3B    & 48        & 128 & 8 & 9\,MB \\
Mixtral-8x7B    & 32        & 8   & 2 & 336\,MB \\
\bottomrule
\end{tabular}
\caption{MoE model characteristics (BF16 weights).}
\label{tab:models}
\end{table}

\subsection{Motivation}
\label{sec:obs}

Using Qwen3-30B-A3B as a running example, we examine how
batched decoding pushes active expert demand past both GPU cache capacity
(\S\ref{sec:obs-cache}) and the overlap window (\S\ref{sec:obs-window})
while making per-expert transport cost dominant (\S\ref{sec:obs-compress}).

\subsubsection{Cache Thrashing and Frozen Residency}
\label{sec:obs-cache}

Standard LRU and LFU policies admit fetched experts immediately
on a cache miss, evicting a resident if the cache is full.
During batched MoE decoding, the union of experts activated across tokens
can exceed the per-layer cache capacity.
In Qwen3 traces from 16 ShareGPT sequences, each step activates an average of
\QwenActiveBfour{} distinct experts per layer at batch size~4 and
\QwenActiveBeight{} at batch size~8.

\begin{figure}[t]
\centering
\setlength{\abovecaptionskip}{4pt}
\includegraphics[width=\linewidth]{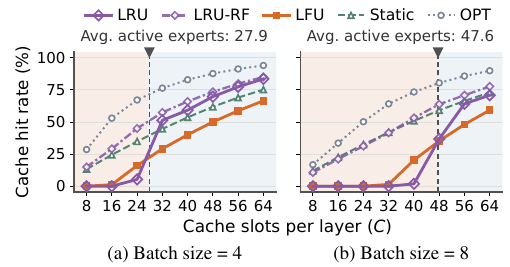}\par
\nointerlineskip
\caption{Cache hit rate under expert-activation trace replay.
}
\label{fig:cache-motivation}
\end{figure}

Figure~\ref{fig:cache-motivation} compares LRU, resident-first
LRU (LRU-RF), and LFU with Static and offline optimal (OPT) caching
across per-layer cache capacities $C$ of 8--64 slots.
Prior offloading work improves on naive LRU by serving cached experts
before loading misses~\cite{mixtraloffloading}; LRU-RF models this
resident-first policy and admits misses in random order.
Static pins each layer's $C$ most frequently activated experts,
profiled offline on disjoint ShareGPT sequences.
OPT uses full future knowledge to retain, after each step, up to $C$
experts per layer whose next uses occur soonest.
Fetched experts may bypass the cache, yielding an idealized hit-rate upper bound.

\para{Thrashing under unconditional admission.}
At 32 slots, increasing batch size from 4 to 8 reduces LRU's hit rate
from 51.4\% to below 0.01\%, while LFU reaches 1.47\%.
Static and OPT achieve 42.0\% and 64.2\%, respectively, showing that
substantial reuse remains despite the capacity constraint.
Under on-demand fetching in ascending ID order, early misses can evict
cached experts needed later in the same step.
At batch size~8 with 32 slots, these evictions eliminate 99.99\% (LRU)
and 96.6\% (LFU) of potential hits.
LRU-RF prevents these intra-step evictions, yet under tight capacity it
barely matches Static and lags far behind OPT (41.7\% versus 64.2\% at
32 slots), because admitting every miss still flushes useful residents
across steps.

\para{Frozen residency across steps.}
At batch size~4, LFU trails Static even when capacity
exceeds the number of active experts.
At batch size~1, each layer activates only eight experts per step, yet a
16-slot LFU cache hits 19.5\% of accesses, versus 55.4\% for LRU.
Standard LFU tracks accesses only during residency,
never decays counts, and resets them on readmission.
Consequently, long-standing residents outlive their utility, while
returning experts remain vulnerable to eviction.
At the trace midpoint, 93.6\% of residents with 16 slots and
96.9\% with 32 slots stay cached for the rest of the trace.
Combined with low hit rates, this persistent residency suggests rankings
dominated by stale popularity.

These observations motivate decoupling fetching from retention so cold
experts can bypass the cache, while adapting resident selection to both
recent and upcoming demand (\S\ref{sec:ladl}).

\subsubsection{Prefetching with a Limited Overlap Window}
\label{sec:obs-window}

Let $W$ denote the time available for prefetches to overlap with
computation before a layer needs its expert weights. The window capacity
is $W/T_e$ expert transfers, where $T_e$ is the per-expert host-to-device (H2D) transfer time.

\begin{figure}[t]
\centering
\setlength{\abovecaptionskip}{4pt}
\includegraphics[width=\columnwidth]{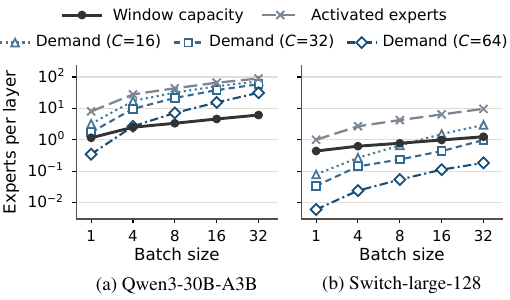}\par
\nointerlineskip
\caption{Window capacity versus H2D demand from uncached active experts
($C$ LRU cache slots per layer).}
\label{fig:window}
\end{figure}

\para{Transfer demand can exceed window capacity.}
Figure~\ref{fig:window} compares H2D demand with measured window capacity ($W/T_e$).
Capacity increases with
batch size as $W$ grows with computation while $T_e$ changes little.
At batch size~4, the window holds 2.5 experts on Qwen3 and 0.6 on
Switch.
Even with a 32-slot LRU cache, Qwen3 must fetch an average of
\QwenHtwodemandBfourCthirtytwo{} experts per layer from host memory at this
batch size. The gap between demand and capacity widens as the batch grows.
On Switch, a cache with at least 32 slots per layer keeps average remaining transfer demand within the window at every tested batch size.

\para{Unused prefetches erode overlap savings.}
At batch size~4, Qwen3's predicted set contains
\QwenFullPredictionBfour{} experts per layer, more than four times the
overlap window's transfer
capacity.
Once prefetch transfers extend beyond the overlap window, incorrect
prefetches consume bandwidth without replacing an on-demand transfer. This
erodes the overlap savings and can make prefetching slower than on-demand
fetching alone.

\para{Caching leaves less reliable prefetch candidates.}
Filtering cache-resident experts lowers precision from
\PredFullPrecision\% over the predicted set to about
\PredStagedPrecision\% among nonresident candidates.
Many correct predictions are already served by the cache, so high
overall precision does not imply equally reliable prefetch
opportunities. This motivates candidate ranking
(\S\ref{sec:warp}).

\subsubsection{Low-Entropy Exponents in Expert Weights}
\label{sec:obs-compress}

On Qwen3 with batch size~4 on the RTX 4090D, on-demand expert transfers
account for 79.7\% of Transformer-block execution time even with a
32-slot LRU cache per layer.
Compression can further shorten expert transfers.

\para{Only exponents compress well.}
We measure the empirical Shannon entropy of the sign, mantissa,
and exponent fields of BF16 expert weights in layer~10 of Qwen3.
The sign bit has an entropy of nearly 1\,bit, and the 7-bit mantissa has an
entropy of 6.973\,bits. Both leave little room for compression.
Only the 8-bit exponent field has low entropy (2.559\,bits), making it the primary target for lossless compression.

\begin{figure}[t]
\centering
\setlength{\abovecaptionskip}{4pt}
\includegraphics[width=\columnwidth]{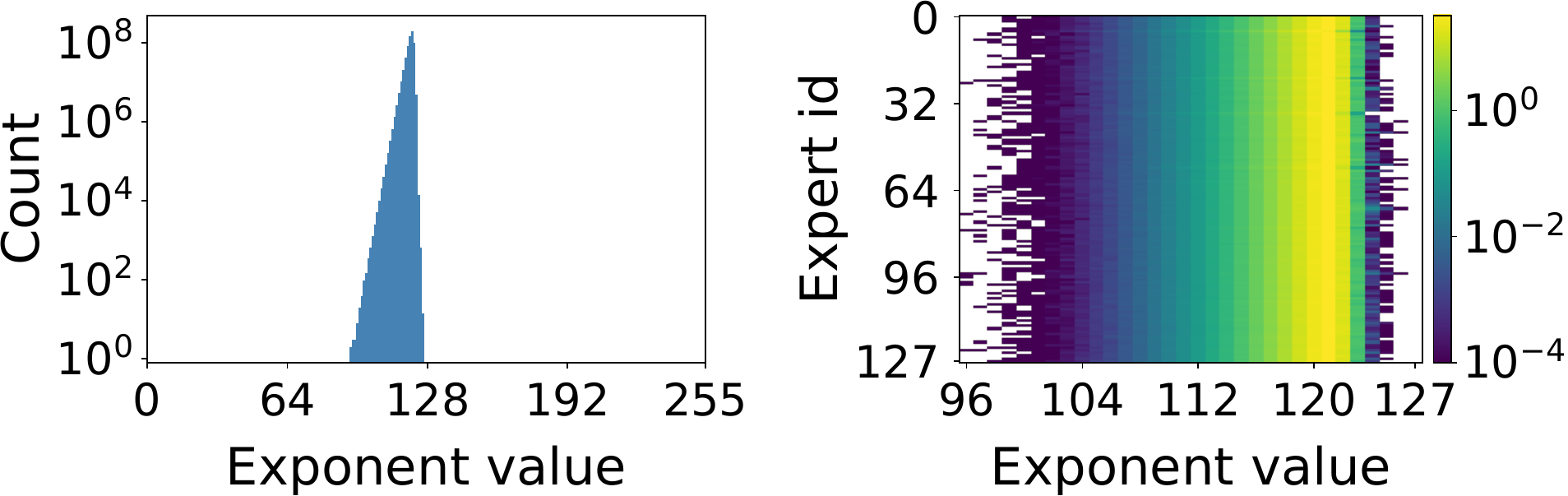}\par
\nointerlineskip
\caption{Exponent distributions of BF16 expert weights.
Left: pooled counts across experts. Right: per-expert percentages.}
\label{fig:exponent}
\end{figure}

\para{Layer-consistent exponent distributions.} The exponents of expert weights are highly concentrated and share similar distributions across experts within a layer. In layer~10, the 604\,M weights across all 128 experts have exponents confined to the range 93--126, and the 8 most frequent values cover 98.34\% of all elements (Figure~\ref{fig:exponent}, left). Every expert shows the same dominant band (118--122) and decay pattern; differences are limited to sparse, low-mass entries at the extremes (Figure~\ref{fig:exponent}, right). These properties make exponent fields well suited to layer-wise lossless compression (\S\ref{sec:lcet}).

\section{\sys Overview}
\label{sec:overview}

\subsection{Architecture and Execution Flow}
\label{sec:overview-flow}

\begin{figure}[t]
\centering
\includegraphics[width=\columnwidth]{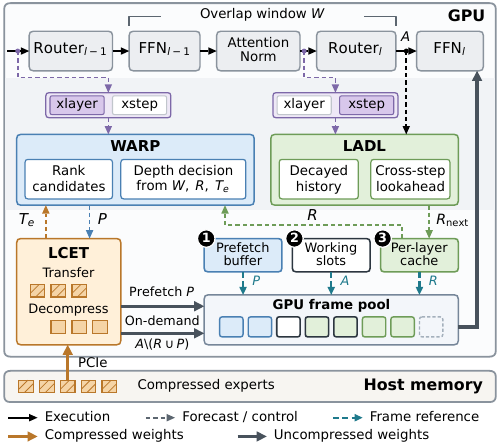}\par\nointerlineskip
\caption{Overview of the \sys architecture.}
\label{fig:overview}
\end{figure}

\sys stores compressed expert weights in host memory
(Figure~\ref{fig:overview}). On the GPU, a shared pool of expert-sized
memory frames backs the prefetch buffer, per-layer
cache, and working slots without copying weights (\S\ref{sec:frames}).
\warp and \ladl share a per-layer predictor whose two heads forecast
activations in the next MoE layer and the next decoding step
(\S\ref{sec:pred}).

During decoding, \sys processes each MoE layer through three stages,
numbered in Figure~\ref{fig:overview}:

\para{\circnum{1} Predict and prefetch.}
The predictor's cross-layer (xlayer) head uses the preceding MoE layer's
router input to forecast which experts the current layer will activate
(\S\ref{sec:pred}).
\warp ranks predicted candidates using prediction confidence, excludes
cache-resident experts, and determines prefetch depth from the available
overlap window. Selected weights cross
PCIe in compressed form and are decompressed by \lcet on the GPU.
Transfer and decompression overlap with intervening computation.

\para{\circnum{2} Verify predictions and fetch missing weights.}
Once the router identifies the active experts, \sys checks the
ranked predictions against this set (\S\ref{sec:warp}). Only active
experts that are neither cached nor scheduled for prefetch require an
on-demand transfer with \lcet decompression. 
The current cache residents remain available throughout this step.

\para{\circnum{3} Run the FFN and update the cache.}
With the weights ready, the expert GEMMs read them in place. \ladl
then updates the layer cache, selecting the next
resident set from the union of cached and active experts using decayed
activation history and the cross-step (xstep) forecast
(\S\ref{sec:ladl}).

\sys leaves expert selection and gating weights to the original
router and restores transferred weights bit for bit. Predictions
guide only data movement and cache retention.

\subsection{Coordinating Expert Transfers}
\label{sec:model}
For one layer in a decoding step, let
$A$ be the experts activated across the batch, $R$ the cache-resident
experts, and $P$ the selected nonresident experts to prefetch. With $W$ and $T_e$ as defined in
\S\ref{sec:obs-window}, we assume a common $T_e$ and on-demand transfers
queued behind prefetches. Under these assumptions, the exposed transfer
time is

\begin{equation}
T_{\mathrm{exp}} =
\max\!\big(0,\ |P|\,T_e - W\big)
+ |A\setminus (P\cup R)|\,T_e.
\label{eq:budget}
\end{equation}
The first term captures prefetch transfers that extend beyond the overlap
window; the second captures transfers of activated experts that are
neither cached nor prefetched.

\ladl avoids transfers for the active experts already in its resident set
($A\cap R$). \warp chooses $P$ to reduce on-demand transfers while limiting
prefetch time beyond $W$. \lcet reduces the per-expert transfer time
$T_e$ in both terms by compressing the weights sent over PCIe.

\subsection{Expert Activation Prediction}
\label{sec:pred}

At layer $l$ and decoding step $t$, the predictor projects router input
$\mathbfit{x}_{l,t}$ to
$\mathbfit{h}_{l,t}=\mathrm{ReLU}(\mathbfit{x}_{l,t}\mathbfit{U}_l)$ using learned
layer-specific weights $\mathbfit{U}_l$. Two linear heads share this
representation.

\para{Cross-layer prediction.}
The xlayer head predicts expert
activations at $(l+1,t)$. Its per-request softmax scores guide \warp's prefetch
ranking (\S\ref{sec:warp}).

\para{Cross-step prediction.}
The xstep head uses a sigmoid to
estimate $p_{i,e}$, the probability that request $i$ activates expert $e$ at
$(l,t+1)$. \ladl combines these forecasts across requests with activation history
to select experts for retention (Eq.~\ref{eq:ladl-key}). The final MoE layer uses
only this head.

For Qwen3 and Switch, we keep the pretrained xlayer projection fixed when
adding the xstep head. For Mixtral, we train both heads and their shared
projection jointly.
Appendix~\ref{app:predictor}
describes predictor training and reports inference cost and the precision of
Qwen3's cross-layer predictions across datasets.

\subsection{GPU Frame Management}
\label{sec:frames}

\begin{figure}[t]
\centering
\setlength{\abovecaptionskip}{4pt}
\includegraphics[width=\columnwidth]{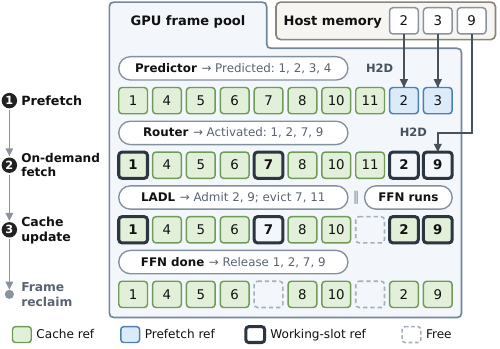}\par\nointerlineskip
\caption{GPU frame lifecycle for one MoE layer.}
\label{fig:transfer-strategy}
\end{figure}

During batched decoding, each layer's FFN computation and cache update
overlap with prefetching for the next layer (Figure~\ref{fig:overview}).
Separating prefetch buffers, layer caches, and working storage wastes GPU
memory and incurs device-to-device copies whenever a prefetched or on-demand
expert is executed or admitted into the cache.
Sharing storage in place avoids those copies, but requires tracking
frame lifetimes. Otherwise, concurrent cache updates and next-layer
prefetches either force per-layer synchronization stalls or risk overwriting
weights still in transit or in use by an active FFN.

\para{Shared physical pool, per-layer quotas.}
\sys avoids both problems by decoupling logical cache ownership from
physical GPU storage.
Logically, each layer maintains an independent $C$-slot cache quota,
preventing cross-layer eviction, alongside transient prefetch and working
views.
Physically, layers share a common pool of fixed-size GPU frames.
Each frame stores one expert's uncompressed weights contiguously as a single
allocation and transfer target, while transient prefetch and on-demand frames
are amortized across layers rather than duplicated per layer.

\para{Reference-counted frame lifecycle.}
Each frame is reference-counted across three logical
structures: the expert cache, the prefetch buffer, and the working slots.
It becomes free when its reference count reaches zero
(Figure~\ref{fig:transfer-strategy}).
In stage~\circnum{1}, predictions $\{1,2,3,4\}$ prefetch nonresident experts 2
and 3 into free frames with prefetch references.
In stage~\circnum{2}, once routing activates $A=\{1,2,7,9\}$, working slots
attach references to cached experts 1 and 7, take over prefetched expert 2's
frame, and allocate a free frame for expert 9. Once expert 3's weights
arrive, \sys drops the prefetch reference to its frame.
The expert GEMMs then read all four frames in place via working-slot pointers.
In stage~\circnum{3}, while the FFN runs alongside next-layer prefetching,
\sys adds cache references to the frames of experts 2 and 9 and drops
cache references for 7 and 11.
Expert 11 is inactive, so its frame can be reused immediately.
Evicting expert 7 also frees its logical cache slot, but its working-slot
reference keeps the frame in use. \sys releases all working-slot references
when a compute-stream CUDA event signals FFN completion (\S\ref{sec:impl}).

\section{\ladl: Lookahead Decayed LFU Caching}
\label{sec:ladl}

\ladl manages the resident set $R$ in Eq.~\ref{eq:budget} to avoid
repeated transfers of hot experts (Algorithm~\ref{alg:ladl}). It keeps $R$ intact
during fetching and, once all active experts are ready, updates it using
decayed activation scores and next-step forecasts.

\para{Decoupling fetching from retention.}
When a layer activates more experts than its cache holds ($|A|>C$),
admitting every miss flushes useful residents even when cached hits are
served first (\S\ref{sec:obs-cache}). Skipping cache updates altogether,
however, prevents the cache from adapting. Using the shared frame pool
(\S\ref{sec:frames}), \ladl keeps the resident set $R$ intact while misses
are loaded into transient frames. Once all active experts are ready for the
FFN, it makes a single retention decision over $R\cup A$. In stage~\circnum{3} (Figure~\ref{fig:transfer-strategy}), \ladl selects up to $C$ experts from $R\cup A$: low-scoring misses bypass the cache, unused
prediction~3 is never admitted, and inactive resident~4 remains eligible
for retention alongside the active experts.

\para{Global scoring with temporal decay.}
Each MoE layer has a fixed set of experts, so a fixed-size table suffices
to track the activation history of every expert in the layer.
\ladl keeps each expert's score $s_e$ and most recent activation step
$t_e^{\mathrm{last}}$ even after eviction. At each retention decision,
it scales all scores by $\gamma\in(0,1)$ before adding the contribution
from the current step:
\begin{equation*}
s_e \leftarrow \gamma\,s_e +
\begin{cases}
\mathbf{1}[e\in A], & \text{decode,} \\
\beta\,f_e,         & \text{prefill.}
\end{cases}
\end{equation*}
During decoding, an expert receives one increment if any request activates
it. During prefill, a binary increment would ignore how often prompt
tokens activate each expert. \ladl instead weights each expert's update
by its activation frequency. Here, $f_e$ is the fraction of prompt tokens
in the batch that activate expert $e$, and $\beta$ scales the prefill contribution.
The first decoding step inherits the resident set and activation history from
prefill.

\para{Lookahead.}
Because experts are shared across the batch, a cached expert is useful
even if only one request needs it. Assuming independence across requests,
\ladl estimates the probability that at least one request activates
expert $e$ in the next step as $q_e=1-\prod_i(1-p_{i,e})$, using the
xstep head's per-request forecasts $p_{i,e}$ (\S\ref{sec:pred}).
During decoding, \ladl combines $q_e$ with the historical
score $s_e$ to rank candidates in $R\cup A$ using
\begin{equation}
\kappa_e = \lambda\,q_e + (1-\lambda)\,\frac{s_e}{s_{\max}},
\label{eq:ladl-key}
\end{equation}
where $s_{\max}$ is the largest historical score in the layer and
$\lambda\in[0,1]$ sets the weight of the forecast. With a strong next-step
forecast, \ladl can therefore retain an inactive resident instead of a
candidate with a higher historical score.
During prefill or when no forecast is available, \ladl ranks candidates
by $s_e$ alone.
It retains up to $C$ experts in rank order, breaking ties
by most recent activation and then by lowest expert ID.

\begin{algorithm}[!t]
\caption{\ladl cache update for one decoding step}
\label{alg:ladl}
\small
\begin{tabular}{@{}l@{\hspace{0.65em}}l@{}}
\textbf{Inputs} & Active experts $A$; optional per-request forecasts \\
                & $p_{i,e}$ of next-step activation. \\
\textbf{Parameters} & Capacity $C$, decay $\gamma$, lookahead weight $\lambda$. \\
\textbf{State} & Residents $R$, step counter $t$, scores $s_e$, \\
               & last activation steps $t_e^{\mathrm{last}}$.
\end{tabular}
\algtext*{EndIf}
\algtext*{EndFor}
\algrenewcommand{\alglinenumber}[1]{\scriptsize #1:}
\begin{algorithmic}[1]
\State $t \gets t+1$;\quad $t_e^{\mathrm{last}} \gets t$ for $e\in A$
\State $s_e \gets \gamma s_e + \mathbf{1}[e\in A]$ for every expert $e$
\State $U \gets R\cup A$;\quad $\kappa_e \gets s_e$ for $e\in U$
\If{a forecast is available}
  \State $s_{\max} \gets \max_j s_j$ over all experts in the layer
  \ForAll{$e\in U$}
    \State $q_e \gets 1-\prod_i(1-p_{i,e})$
    \State $\kappa_e \gets \lambda q_e+(1-\lambda)s_e/s_{\max}$
  \EndFor
\EndIf
\State Select the first $\min(C,|U|)$ experts from $U$ for $R_{\mathrm{next}}$,
\Statex \hspace{\algorithmicindent}ordered by $(\kappa_e\downarrow,\ t_e^{\mathrm{last}}\downarrow,\ e\uparrow)$
\State Release cache references for $R\setminus R_{\mathrm{next}}$
\State Add cache references to frames of $R_{\mathrm{next}}\setminus R$
\State $R \gets R_{\mathrm{next}}$
\end{algorithmic}
\end{algorithm}

\section{\warp: Window-Aware Rank-Prioritized Prefetching}
\label{sec:warp}

\warp chooses the prefetch set $P$ in Eq.~\ref{eq:budget} to balance window overruns against on-demand fetches for active experts outside $P\cup R$.
To do so, it ranks predicted candidates before cache filtering, selects the prefetch depth $D=|P|$ that minimizes expected exposed transfer time, and estimates the overlap window, per-expert transfer time, and candidate precision online.

\para{Rank-prioritized candidate selection.}
At each MoE layer, the xlayer head predicts a top-$k$ expert set for
each request (\S\ref{sec:pred}). \warp takes their union and orders the
candidates by
\mbox{$(\mathrm{votes}\downarrow,\ \mathrm{maxprob}\downarrow,\ \mathrm{id}\uparrow)$}:
the number of requests predicting an expert, its highest softmax probability
among them, and its expert ID.
\warp assigns each candidate its rank $r$ before excluding cached experts
in $R$. Because many high-confidence predictions hit the cache
(\S\ref{sec:obs-window}), filtering first would promote weaker nonresident
candidates into top ranks and inflate their estimated activation
probabilities.
\warp then prefetches the first $D$ nonresident candidates, with ranks
$r_1,\ldots,r_D$, where $D=|P|$ is the prefetch depth.

\begin{figure}[t]
\centering
\includegraphics[width=\columnwidth]{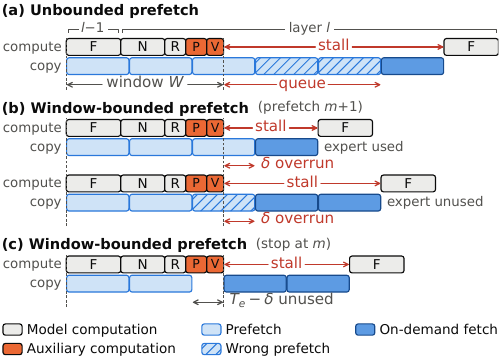}
\caption{FFN stalls at different prefetch depths ($W=2.5T_e$).
F denotes the MoE FFN, N attention and norm, R routing, P prediction,
and V verification.}
\label{fig:warp-timeline}
\end{figure}

\para{Window-aware depth selection.}
Figure~\ref{fig:warp-timeline} illustrates the transfer stall
$T_{\mathrm{exp}}$ before a layer's FFN at different prefetch depths.
After routing selects $A$, verification identifies $A\setminus(R\cup P)$
for on-demand transfers. The overlap window $W$ spans from prefetch
initiation, at the start of the preceding layer's FFN, until this
verification finishes.

Let $p_r$ be the probability that a candidate at pre-filter rank $r$ is
activated. Given $W$ and $T_e$, prefetching the first $D$ nonresident
candidates $r_1,\ldots,r_D$ yields the expected exposed transfer time
under Eq.~\ref{eq:budget}:
\begin{align}
\mathbb{E}[T_{\mathrm{exp}}(D)] &= T_e\,\mathbb{E}[|A\setminus R|] - \sum_{j=1}^{D} p_{r_j} T_e + \max(0,\,D T_e-W), \notag \\
D^\star &= \arg\min_D \mathbb{E}[T_{\mathrm{exp}}(D)].
\label{eq:depth-cost}
\end{align}

Let $m=\lfloor W/T_e\rfloor$ be the largest prefetch depth that fits within the window. 
For $D<m$, the next prefetch fits entirely within the window
and reduces expected $T_{\mathrm{exp}}$ by $p_{r_{D+1}}T_e$.
At $D=m$, the next transfer overruns the window by
$\delta=T_e-(W-mT_e)$, while its expected saving is
$p_{r_{m+1}}T_e$.
For $D\ge m+1$, each additional transfer adds a full $T_e$ to the exposed time and can save at most $T_e$ by replacing an on-demand transfer, so it cannot
reduce expected $T_{\mathrm{exp}}$.
Thus, it suffices to compare depths $m$ and $m+1$:
\begin{equation}
D^\star=m+1 \iff p_{r_{m+1}}>\delta/T_e.
\label{eq:lastslot}
\end{equation}

Relative to stopping at $m$ (Figure~\ref{fig:warp-timeline}c),
prefetching one more expert (Figure~\ref{fig:warp-timeline}b) shortens
the stall by $T_e-\delta$ if that expert is used and lengthens it by
$\delta$ if it is unused.

\para{Online estimation of $W$, $T_e$, and $p_r$.}
To avoid offline calibration across models, batch sizes, weight formats,
and hardware, \warp estimates all three inputs online without stalling the
fetch path.
Using CUDA events (\S\ref{sec:impl}), it brackets the overlap window $W$ on
the compute stream and each layer's prefetched H2D transfers to sample
per-expert $T_e$. Both timings are read lazily on the next layer's prefetch
after the events complete and smoothed across layers with an exponential
moving average.
For each pre-filter rank $r$, \warp maintains a discounted Beta posterior
over $p_r$.
At each verified layer, \warp decays accumulated counts and updates the
posterior for every predicted candidate, including cached and budget-skipped
candidates.
Because exact routing is independent of prefetching, labeling skipped
candidates avoids selection bias and lets dropped ranks recover when
activation rates rise.
Each posterior starts with mean one, giving a cold-start depth of $m+1$
until updates lower the estimate to at most $\delta/T_e$.

\section{\lcet: Lossless Compressed Expert Transport}
\label{sec:lcet}

\begin{figure}[!t]
\centering
\includegraphics[width=\columnwidth]{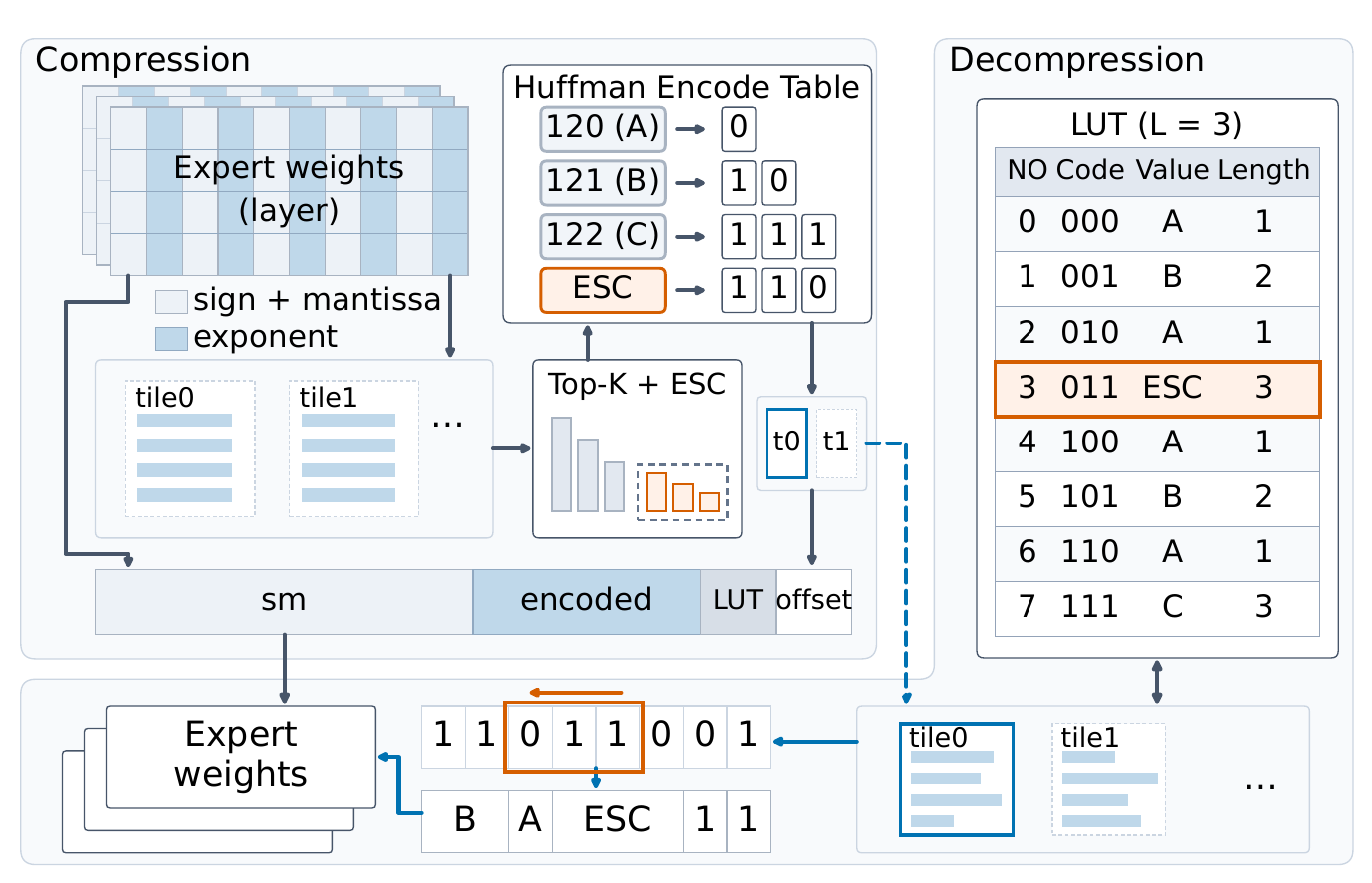}
\par\nointerlineskip
\caption{Offline compression and online decompression in \lcet using Huffman coding and a layer-shared LUT.}
\label{fig:lcet-tables}
\end{figure}

\lcet shortens the per-expert transfer time $T_e$ in Eq.~\ref{eq:budget}
for both prefetches and on-demand fetches by compressing expert weights
in host memory (Figure~\ref{fig:lcet-tables}).
Each expert matrix is encoded offline as sign--mantissa bytes
(\texttt{sm}), a Huffman-coded exponent stream (\texttt{encoded}), and
segment-location metadata (\texttt{offset}). During inference, the GPU
reconstructs the original BF16 weights using a lookup table (LUT)
shared across experts in the layer. Decompression of one expert can
overlap the transfer of the next.

\para{Layer-wise Huffman compression.}
For each layer, \lcet selects the $K$ most frequent exponent values as its symbol set. All remaining values map to a single escape symbol (ESC), whose frequency equals their combined count. \lcet builds a Huffman code over these $K+1$ symbols. A frequent exponent emits its Huffman code; any other exponent emits the ESC code followed by its original 8-bit value in the same bit stream.

Increasing $K$ may lengthen some codes and enlarge the LUT. \lcet selects $K$ separately for each layer through an offline sweep during compression. It chooses the smallest $K$ that yields a near-minimal compressed size while keeping the LUT within the shared-memory capacity of one thread block.

\lcet constructs a $2^L$-entry LUT per layer, where $L$ is the maximum Huffman code length. A code of length $\ell$ is replicated into the $2^{L-\ell}$ entries whose low $\ell$ bits match the code, and each entry stores the symbol and code length. Because Huffman codes are prefix-free, each entry maps to exactly one symbol. Sharing one LUT across all expert tensors in a layer avoids per-tensor table storage and transfer. For parallel decompression, \lcet partitions \texttt{encoded} into segments and records their starting bit offsets. These offsets account for only a small fraction of the total transfer size.

\para{Pipelined transfer and decompression.}
The kernel assigns one segment to each thread and decodes them in parallel.
Starting at the \texttt{offset}, each thread
uses an $L$-bit sliding window to retrieve each symbol and its code length in a single LUT lookup.
For a regular symbol, the thread advances the window by the corresponding code length; for ESC, it advances the window by the ESC code length and then consumes the next 8 raw bits as the exponent value. Both paths share the same sliding window, keeping the stream bit-contiguous and avoiding byte alignment.

\lcet uses separate CUDA streams and two staging buffers synchronized by CUDA
events to overlap one expert's decompression with the next expert's transfer.
Across all three models, transferring a compressed expert takes substantially
longer than decompressing it (Table~\ref{tab:compression-cost}).
For consecutive fetches, each subsequent transfer can therefore hide the
preceding expert's decompression time, leaving only the final decompression
exposed.

\sys caches the reconstructed BF16 weights, which expert GEMMs read in place on a cache hit.
Under the same GPU memory budget, caching compressed weights could keep more experts resident~\cite{fluxmoe} and reduce PCIe transfers.
However, on every hit to a compressed entry, \sys would need to decompress its weights into a separate BF16 frame.
We leave the design of a compressed expert cache for \sys{} to future work.

\section{Implementation and Evaluation}
\label{sec:eval}

\subsection{System Implementation}
\label{sec:impl}

\para{Prototype integration.}
We implement \sys{} on top of FasterTransformer with approximately
4,500 lines of new or modified C++/CUDA code.
We extend it to support Qwen3 and Mixtral, porting both models with the
assistance of AI coding agents; we reviewed and tested all generated code.

\para{Offline preparation.}
Before deployment, \sys trains per-layer predictors on traced router
activations (Appendix~\ref{app:predictor}) and encodes expert weights into
\lcet payloads (Figure~\ref{fig:lcet-tables}). Both steps are excluded from inference timing.

\para{Streams and synchronization.}
During decoding, \sys uses four CUDA streams: a compute stream for model
kernels, predictor kernels, and host readback, a fetch stream that orders
prefetch and on-demand transfers, and two \lcet streams that overlap GPU
decompression of one expert with the host-to-device transfer of the next
(\S\ref{sec:lcet}). The compute stream waits on a CUDA event until
all required weights are ready before launching the expert GEMMs. A
post-FFN completion event tells the runtime when it can release the
working-slot references (\S\ref{sec:frames}). \warp measures $W$ using
compute-stream events recorded immediately before the preceding layer's
first expert GEMM and prior to waiting for the current layer's weights
(\S\ref{sec:warp}). Auxiliary streams are non-blocking, so they do not synchronize
implicitly with the legacy default stream. Pinned readback buffers persist
across layers, because freeing pinned host memory synchronizes the device.

\subsection{Experimental Setup}
\label{sec:eval-setup}

\para{Platform and models.}
We evaluate \sys{} on two GPU platforms over PCIe~Gen4~$\times$16, each
with a 100\,GB host-memory limit. The RTX~4090D platform pairs a 24\,GB
GPU with 10 AMD EPYC~7742 CPU cores, and the A40 platform pairs a 48\,GB
GPU with 6 Intel Xeon Gold~6334 CPU cores. Our evaluation uses the three
MoE models in Table~\ref{tab:models}: Qwen3-30B-A3B~\cite{qwen3},
Switch-large-128~\cite{switchtransformers}, and Mixtral-8x7B~\cite{mixtral}.

\para{Baselines and configurations.}
We compare \sys with five offloading baselines and also evaluate the CPU--GPU
hybrid engine KTransformers~\cite{ktransformers} (\S\ref{sec:eval-e2e}).
MoE-Infinity~\cite{moeinfinity} and DeepSpeed~\cite{zeroinfinity}
run all three models. llama.cpp~\cite{llamacpp} and
vLLM~\cite{vllm} do not support Switch's encoder--decoder MoE
architecture, so we evaluate them on Qwen3 and Mixtral, while the public
implementation of Diff-MoE~\cite{diffmoe} supports only Switch.
MoE-Infinity matches each request's expert activations against traced
activation patterns to guide prefetching and caching in a GPU expert
pool shared across layers.
DeepSpeed uses ZeRO-3 CPU offload with parameter prefetching and no
persistent expert cache. llama.cpp executes experts on the GPU with a
segmented LRU expert cache. vLLM combines layer-granular transfers with
static expert residency. Diff-MoE combines learned expert prediction
with a per-layer expert cache.
Where supported, we give all systems the same GPU expert cache budget:
13.5, 6, and 10.5\,GB for Qwen3, Switch, and Mixtral on the RTX~4090D
(32, 32, and 1 slot per layer) and 27, 12, and 31.5\,GB on the A40
(64, 64, and 3 slots per layer). We also compare \sys and
the baselines at matched peak GPU memory use (Figure~\ref{fig:equal-mem}).
\sys uses $\lambda=\LambdaMain$, $\gamma=0.9$, and $\beta=10$ for all models.
Appendix~\ref{app:cache-sens} evaluates sensitivity to these hyperparameters.

\begin{figure*}[!t]
\centering
\setlength{\abovecaptionskip}{3pt}
\includegraphics[width=\textwidth]{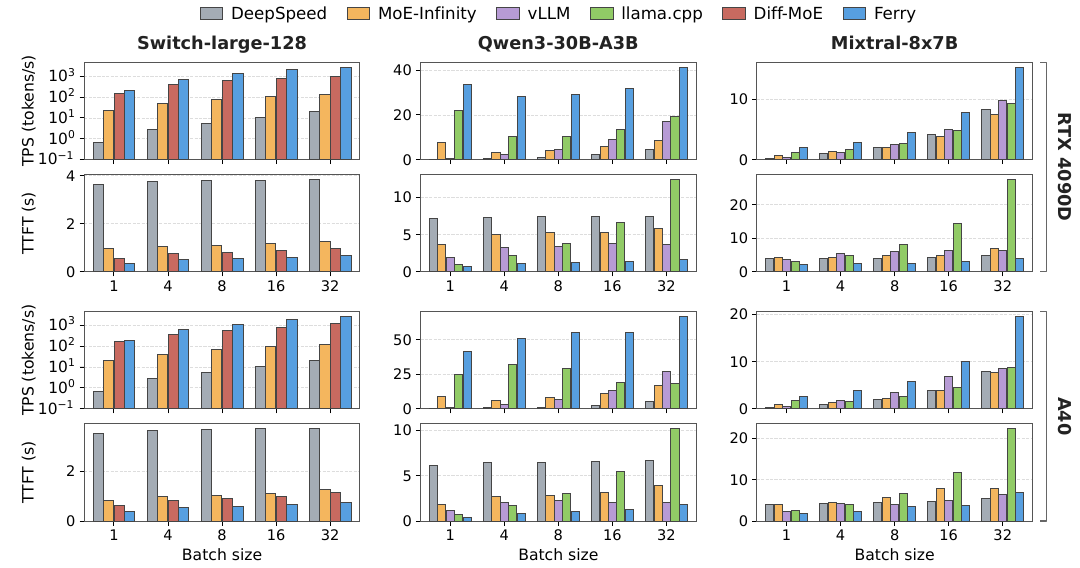}\par\nointerlineskip
\caption{End-to-end inference performance across models, batch sizes, and GPU platforms.}
\label{fig:e2e}
\label{fig:e2e-tps}
\label{fig:e2e-ttft}
\end{figure*}

\para{Workloads and datasets.}
Our default workload uses held-out ShareGPT prompts with static batches
$B{\in}\{1,4,8,16,32\}$, 256 input and 256 output tokens per request,
and greedy decoding. To test generalization, we also evaluate
WildChat~\cite{zhao2024wildchat} and XSum~\cite{narayan2018xsum} prompts
and output sequences up to 2,048 tokens (Figure~\ref{fig:generalization}).

\para{Metrics and measurement.}
We report time to first token (TTFT), defined as the mean
first-token latency across requests in a batch, and aggregate decode
throughput in tokens per second (TPS) excluding TTFT. Reported metrics are arithmetic means
over three runs following warm-up.

\subsection{End-to-End Performance}
\label{sec:eval-e2e}
\label{sec:eval-sota}

\para{Decode throughput and batch scaling.}
\sys achieves the highest decode throughput in all 30 configurations
(Figure~\ref{fig:e2e}). Across models and batch sizes, it delivers
1.31--2.82$\times$ the throughput of the fastest baseline on the 4090D
and 1.18--2.95$\times$ on the A40. Diff-MoE leads the baselines on Switch,
while llama.cpp or vLLM leads on Qwen3 and Mixtral. At $B=32$ on the A40,
\sys's cache hit rate exceeds Diff-MoE's by 7.5 percentage points on
Switch and llama.cpp's by 63.2 points on Qwen3.

Batching helps most when additional requests can reuse expert weights
already on the GPU or fetched for other requests. Increasing $B$ from 1
to 32 on the 4090D raises \sys's throughput by a factor of 13.21 on
Switch and 7.78 on Mixtral, but only 1.23 on Qwen3. This is because the
number of active experts per layer grows much faster with batch size on
Qwen3 than on Switch or Mixtral. Switch routes each token to one expert
per layer. Even at $B=32$, only 9.7 experts per decoder layer are active
on average, well within its 32-slot cache.
Mixtral has only eight experts per layer, so its active set quickly
saturates. At $B=16$, an average of 7.8 are already active, and doubling
the batch nearly doubles throughput. Qwen3 routes each token to eight of
128 experts. Its mean active set grows from 8 experts per layer at $B=1$
to 92.1 at $B=32$, far beyond the 32 cache slots. Under this pressure, a larger batch can even reduce
throughput. As $B$ grows from 1 to 8, llama.cpp's cache hit rate falls
from 77.8\% to 0.6\% and its decode throughput drops by more than half. On the A40,
with 64 slots per layer, \sys's Qwen3 throughput rises across the tested
batch sizes.

\begin{figure}[t]
\centering
\setlength{\abovecaptionskip}{3pt}
\includegraphics[width=\columnwidth]{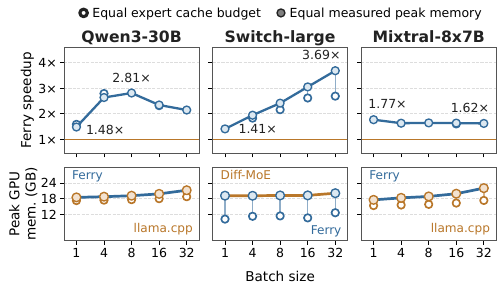}\par\nointerlineskip
\caption{\sys's decode speedup at matched peak GPU memory.
Top: speedup over llama.cpp and Diff-MoE. Bottom: measured peaks, with
lines for the fixed-cache system and markers for the system whose cache
is enlarged to match peak memory (coincident markers appear filled).}
\label{fig:equal-mem}
\end{figure}

\para{Throughput at matched peak GPU memory.}
Equal expert cache budgets can yield different peak GPU memory use because
buffer and workspace sizes differ. For example, Diff-MoE reserves a 6\,GB
transfer buffer alongside its 6\,GB cache. At matched peak GPU memory on
the 4090D, \sys delivers 1.41--3.69$\times$ the decode throughput of the
fastest caching baseline for each model (Figure~\ref{fig:equal-mem}).
To match the peaks, we enlarge llama.cpp's cache on Qwen3 and Mixtral and
\sys's cache on Switch. On Qwen3, the larger cache raises llama.cpp's
throughput by 6--7\% at $B\le4$ but does not improve throughput at
$B\ge8$, where the active expert set still exceeds cache capacity.
On Mixtral, enlarging llama.cpp's shared cache yields no additional cache
hits. Between successive executions of a layer, the other 31 layers
access at least 62 distinct experts, exceeding even the largest cache's
46 slots. \sys's per-layer cache prevents these cross-layer evictions.
On Switch at $B=32$,
expanding \sys's cache from 32 to 72 slots per layer raises its cache
hit rate from 77\% to 97\% and its throughput by 37\%.

\para{Time to first token.}
\sys achieves the lowest TTFT in 29 of 30 configurations and reduces it
by 34.0\% on average relative to the lowest-latency baseline in each
configuration. On Switch, \sys fetches encoder experts on demand during
prefill. Compressing their weights reduces the amount of data that must
cross PCIe before the first token can be produced. Across both GPUs,
\sys's Switch TTFT is 32.3--35.6\% lower than Diff-MoE's. For Mixtral
on the A40 at $B=32$, however, \sys's TTFT is 6.84\,s, compared
with 5.58\,s for DeepSpeed and 6.40\,s for vLLM. During prefill, both
baselines overlap layerwise weight transfers with computation, while
\sys fetches experts synchronously.

\begin{figure}[t]
\centering
\setlength{\abovecaptionskip}{3pt}
\includegraphics[width=\columnwidth]{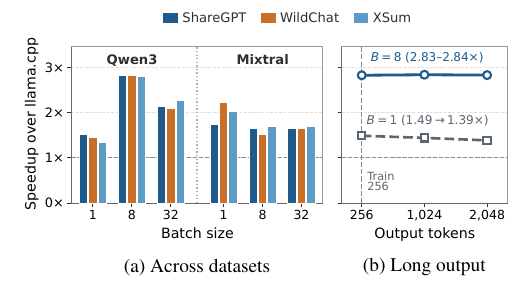}\par\nointerlineskip
\caption[Decode speedup over llama.cpp across datasets and output lengths.]{\sys's decode speedup over llama.cpp across datasets and output lengths
using ShareGPT-trained predictors. (a) Qwen3 and Mixtral with 256 output
tokens per request. (b) Qwen3 on WildChat up to 2,048 output tokens.}
\label{fig:generalization}
\end{figure}

\para{Generalization across datasets and output lengths.}
With predictors trained on ShareGPT, \sys retains its decode throughput
advantage over llama.cpp on both WildChat and XSum across all tested batch
sizes for Qwen3 and Mixtral (Figure~\ref{fig:generalization}(a),
Appendix~\ref{app:more-datasets}). For example, at $B=8$ on Qwen3,
\sys achieves 2.79--2.82$\times$ llama.cpp's decode throughput across all
three datasets. When Qwen3 generates 2,048 tokens per request on WildChat,
\sys still delivers 1.39$\times$ llama.cpp's decode throughput at $B=1$
and 2.83$\times$ at $B=8$ (Figure~\ref{fig:generalization}(b),
Appendix~\ref{app:long-horizon}).

\para{Comparison with CPU--GPU hybrid execution.}
We compare \sys with KTransformers~\cite{ktransformers} on Qwen3 using
BF16 weights and 32 GPU cache slots per layer on the 4090D
(Appendix~\ref{app:ktransformers}). During decoding, KTransformers
executes nonresident experts on the CPU, avoiding the PCIe weight
transfers that \sys needs for GPU execution. On the AMD
EPYC~7742 host, \sys delivers 1.94--3.52$\times$ KTransformers' decode
throughput. Moving KTransformers to an Intel Xeon Gold~6430 with AVX-512
and AMX for BF16 operations raises its throughput by 1.64--1.84$\times$
at $B\geq4$. Across all tested batch sizes, \sys on EPYC delivers
1.06--3.95$\times$ the throughput of KTransformers on Xeon. With GPU
prefill in both systems, \sys reduces TTFT by 62.8--82.8\%.

\subsection{Ablation Study}
\label{sec:eval-ablation}

\begin{figure}[t]
\centering
\includegraphics[width=\columnwidth]{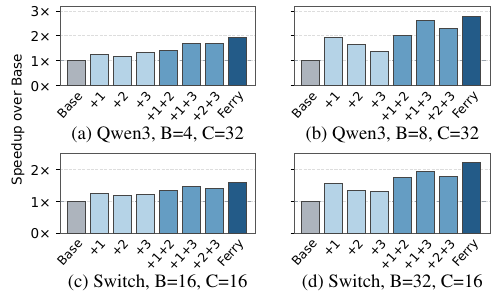}\par\nointerlineskip
\caption[Decode throughput of all eight combinations.]{Decode throughput of all eight combinations of \ladl{} (1), \warp{} (2), and \lcet{} (3), normalized
to Base (on-demand fetching, per-layer LRU, raw weights).}
\label{fig:ablation}
\end{figure}

We ablate all eight combinations of \ladl, \warp, and \lcet{} on the RTX 4090D
(Figure~\ref{fig:ablation}) to measure their individual and interaction effects
(Eq.~\ref{eq:budget}). Base keeps \sys's frame pool (\S\ref{sec:frames}),
runtime (\S\ref{sec:impl}), and per-layer cache while fetching raw weights
on demand with LRU, isolating these
mechanisms from backend differences and cross-layer eviction. The full system
achieves the highest decode throughput in all four settings, delivering
1.93--2.77$\times$ Base on Qwen3 and 1.61--2.23$\times$ on Switch.

\para{Compression gives a batch-insensitive gain.}
\lcet alone achieves 1.33--1.38$\times$ on Qwen3 and 1.23--1.32$\times$ on
Switch, varying less with batch size than \ladl or \warp. Because \lcet is
lossless, it leaves expert activations and cache decisions unchanged; every
transfer simply becomes cheaper by the same fraction, so the speedup stays
nearly constant as batch size changes the number of misses.

\para{Capacity pressure shifts the advantage toward caching.}
\ladl's gain grows with batch size, rising from \LadlSpeedupBfourCthirtytwo$\times$ to
1.93$\times$ on Qwen3 and from 1.25$\times$ to 1.58$\times$ on Switch.
Unlike compression, which makes each transfer cheaper, \ladl avoids
transfers altogether, and avoided transfers grow in value as the active
expert set grows relative to cache capacity. Under over-capacity pressure,
LRU thrashes while \ladl preserves cross-step reuse (\S\ref{sec:eval-cache}).

\para{Compression and prefetching reinforce each other.}
In three of the four settings (all except Switch at $B=16$),
\warp+\lcet exceeds the product of their standalone speedups.
On Qwen3 at $B=4$, \warp+\lcet reaches 1.68$\times$ versus a 1.59$\times$
product, lifting \warp's gain from 19\% over Base to 26\% over \lcet.
\lcet shrinks $T_e$ without removing candidates, so \warp packs more
experts into the same overlap window (\S\ref{sec:eval-prefetch}),
hiding a larger share of the shortened step time
(Appendix~\ref{app:prefetch-depth}).

\para{Better caching leaves less for prefetching to hide.}
By contrast, \ladl retains likely experts, leaving fewer and less reliable
uncached candidates (\S\ref{sec:obs-window}).
With the same predictor, \warp's gain drops from 66\% over Base to 5\%
over \ladl on Qwen3 at $B=8$, and from 18--34\% to 9--10\% in
the other three settings. Adding \warp to \ladl+\lcet raises decode
throughput by 6--15\% across all four settings.

\subsection{Cache Retention Under Capacity Pressure}
\label{sec:eval-cache}

\begin{table}[t]
\centering\footnotesize
\setlength{\tabcolsep}{1.0pt}
\begin{tabular*}{\columnwidth}{@{\extracolsep{\fill}}rrrrrr@{\hspace{5pt}}rrr@{}}
\toprule
\multirow{2}{*}[-3pt]{\shortstack{Cache\\[3.5pt]pressure}} & \multicolumn{5}{c}{Cache hit rate (\%)} &
   \multicolumn{3}{c@{}}{TPS speedup ($\times$)} \\
\cmidrule(r{3pt}){2-6}\cmidrule{7-9}
         & LRU & LFU & \ladld & \ladldg & \ladl
         & \ladld & \ladldg & \ladl \\
\midrule
0.25 & 77.3 & 69.7 & 72.3 & 80.7 & \textbf{82.4} & 0.86 & 1.12 & \textbf{1.16} \\
0.50 & 55.0 & 44.4 & 48.2 & 58.1 & \textbf{63.7} & 0.90 & 1.07 & \textbf{1.18} \\
0.87 & 49.4 & 36.6 & 49.6 & 57.2 & \textbf{61.8} & 1.00 & 1.16 & \textbf{\LadlSpeedupBfourCthirtytwo} \\
\addlinespace[3pt]
1.49 &  0.2 & 10.1 & 42.5 & 48.0 & \textbf{50.6} & 1.69 & 1.84 & \textbf{1.93} \\
1.74 &  0.0 & 0.1 & 29.6 & 35.1 & \textbf{38.6} & 1.39 & 1.50 & \textbf{1.57} \\
2.98 &  0.0 & 0.0 & 21.8 & 28.1 & \textbf{28.8} & 1.26 & \textbf{1.37} & 1.34 \\
\bottomrule
\end{tabular*}
\caption[Comparison of cache policies.]{Comparison of cache policies. Cache pressure is the mean number
of distinct active experts divided by the per-layer cache capacity in slots.
Speedup is relative to LRU.
Starting from LFU, \ladld decouples fetching from retention, \ladldg adds global decayed scoring
($\lambda=0$), and \ladl adds lookahead.}
\label{tab:ladl-od}
\end{table}

On Qwen3, we vary batch size $B$ and per-layer cache capacity $C$ to test when higher
cache hit rates translate into higher decode throughput (Table~\ref{tab:ladl-od}).
All policies fetch uncompressed expert weights on demand. In table order, the $(B,C)$ settings are
$(1,32)$, $(1,16)$, $(4,32)$, $(8,32)$, $(4,16)$, and $(8,16)$.

\para{Decoupled retention prevents over-capacity thrashing.}
At a cache pressure of 1.49, decoupled retention lets cold experts bypass
the cache and raises LFU's hit rate from 10.1\% to 42.5\%. \ladldg also tracks
experts after eviction and discounts older activations, lifting hit rates by another
5.5--6.3 percentage points across the three settings where demand
exceeds capacity. At lower pressure (0.25--0.50), undecayed \ladld still
suffers from frozen residency (\S\ref{sec:obs-cache}) and trails LRU at
0.86--0.90$\times$, whereas temporal decay in \ladldg recovers a
1.07--1.12$\times$ speedup.

\para{Lookahead helps most under moderate pressure.}
At a cache pressure of 0.50, lookahead raises the cache hit rate from
58.1\% to 63.7\% and the throughput speedup over LRU from 1.07$\times$
to 1.18$\times$. At the highest cache pressure of 2.98, even correctly predicted
experts compete for limited cache slots. The cache hit rate rises from
28.1\% to 28.8\%, but the speedup falls from 1.37$\times$ to 1.34$\times$,
as the 0.7-point hit-rate gain does not offset predictor overhead.

\para{Hyperparameter sensitivity.}
Across Table~\ref{tab:ladl-od}, \ladl's hit rate varies little around
the default settings ($\gamma{=}0.9$, $\lambda{=}\LambdaMain$,
$\beta{=}10$; Appendix~\ref{app:cache-sens}): tuning $\gamma$ and
$\lambda$ at $B{\in}\{4,8\}$ adds at most 0.25 percentage points,
shifting $\lambda$ to 0.5 or 0.7 changes it by under 0.35 points, and
varying $\beta{\in}\{5,10,20\}$ by at most 0.06 points. Weighting
prefill activations ($\beta{=}10$ versus 0) mainly helps early decoding,
lifting hit rate by 1.27--8.29 points over the first 16 steps.

\subsection{Prefetch Depth and Candidate Selection}
\label{sec:eval-prefetch}

\begin{figure}[t]
\centering
\setlength{\abovecaptionskip}{0pt}
\includegraphics[width=\columnwidth]{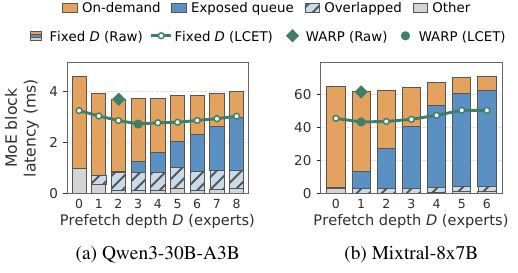}\par\nointerlineskip
\caption{MoE-block latency across prefetch depths at $B=4$ ($D{=}0$: on-demand).
Bars decompose uncompressed (Raw) latency; \warp markers sit at the mean selected depth.}
\label{fig:kbudget}
\end{figure}

\para{Finite windows bound useful prefetch depth.}
At $B=4$, deeper prefetching initially hides more transfer time, but
incorrect predictions beyond the overlap window add queueing delay
(Figure~\ref{fig:kbudget}). On Qwen3, shorter transfers with \lcet{} shift the best fixed depth
from 2 to 3, while the mean depth chosen by the \warpdepth rises from
\QwenSweepDepthRawBfour{} to \QwenSweepDepthLcetBfour{}. On Mixtral, both
depths are 1 with either weight format. Across all four settings, the
selector matches the best fixed depth and block latency without
per-configuration tuning.

\para{The \warpdepth improves on fixed rounding.}
On Qwen3 with \lcet{} at $B=1$, mean MoE-block latency across three runs
is 0.676\,ms when rounding $W/T_e$ down, 0.675\,ms when rounding up, and
0.600\,ms with the selector (an 11\% reduction). In a traced run, the
selector prefetches one additional expert beyond $\lfloor W/T_e\rfloor$
in 25.1\% of decisions (6,022 of 23,970).
For example, two decisions at the same Qwen3 layer have $W/T_e\approx1.33$,
giving $m=1$ and a threshold $\delta/T_e\approx0.67$. The selector
prefetches the second uncached candidate when its prediction rank is 5
($p=0.97$) and skips it when its rank is 8 ($p=0.58$).

\subsection{Compression and Decompression}
\label{sec:eval-compression}

\para{Decompression overlaps with transfer.}
\lcet{} reduces expert weights to about 68--69\% of their original size across the three models (Table~\ref{tab:compression-cost}). Because $T_{\mathrm{dec}} < T_e^{\mathrm{lcet}}$ for all three models, each expert's decompression is hidden by the next transfer, exposing only the final $T_{\mathrm{dec}}$. On the 4090D, even a single expert fetch reduces combined transfer and decompression time by 8--22\%. As more experts are fetched, the final decompression is amortized, and the reduction approaches the 24--31\% saving in transfer time alone.

\begin{table}[t]
\centering\small
\setlength{\tabcolsep}{4pt}
\begin{tabular}{l rr rrr}
\toprule
 & \multicolumn{2}{c}{Weights (GB)} & \multicolumn{3}{c}{Per expert (ms)} \\
\cmidrule(lr){2-3}\cmidrule(lr){4-6}
Model & Raw & LCET & $T_e^{\mathrm{raw}}$ & $T_e^{\mathrm{lcet}}$ & $T_{\mathrm{dec}}$ \\
\midrule
Qwen3   & 54.00 & 37.45 & 0.362 & \TeQwenLcetTable & 0.060 \\
Switch  & 48.00 & 33.08 & 0.664 & 0.457 & 0.070 \\
Mixtral & 84.00 & 57.35 & 13.50 & 9.74  & 0.752 \\
\bottomrule
\end{tabular}
\caption[Expert weight sizes, per-expert transfer, and decompression times.]{Expert weight sizes, per-expert transfer ($T_e^{\mathrm{raw}}$, $T_e^{\mathrm{lcet}}$), and decompression times ($T_{\mathrm{dec}}$) on the 4090D.
}
\label{tab:compression-cost}
\end{table}

\begin{figure}[t]
  \centering
  \includegraphics[width=\columnwidth]{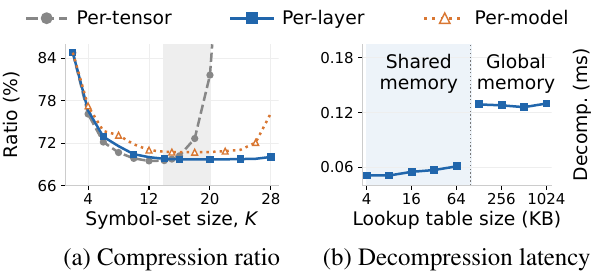}\par\nointerlineskip
  \caption{Compression efficiency and decompression cost on Qwen3.
  (a) Compression ratios for layer 0.
  (b) Decompression time per expert.}
  \label{fig:abl}
\end{figure}

\para{Layer-wise tables balance size and compression.} Figure~\ref{fig:abl}(a) compares per-tensor, per-layer, and per-model sharing on layer 0 of Qwen3 as the symbol-set size $K$ varies. It reports compressed size as a percentage of original size (the compression ratio). Per-tensor tables lower this ratio by at most 0.9 percentage points for $K{\le}14$, but incur substantial storage overhead: at $K{=}16$, they occupy 1.58\,GB across the model, compared with only 2.9\,MB for per-layer tables. A per-model table matches per-layer tables on most layers, but increases the ratio by at least 1.0 percentage point on layer 0 for $K{=}14$--$20$.

\para{Small tables preserve decompression efficiency.} A larger $K$ enlarges the lookup table and slows decompression. On the 4090D, decoding one expert takes $\DecodeTimeSmemLo$--$\DecodeTimeSmemHi$\,ms for tables up to 64\,KB, versus $\DecodeTimeHbmLo$--$\DecodeTimeHbmHi$\,ms once tables exceed the 99\,KB shared-memory limit per thread block (a \DecodeStepRatioRange$\times$ slowdown; Figure~\ref{fig:abl}(b)). Yet the compression ratio varies by less than 0.1 percentage points over $K{=}14$--$20$ (Figure~\ref{fig:abl}(a)), supporting \lcet's choice of a small per-layer $K$ whose lookup table fits in shared memory (\S\ref{sec:lcet}).

\section{Related Work}
\label{sec:related}

\para{Expert prefetching and caching.}
MoE offloading systems use gate reuse~\cite{mixtraloffloading,fate,adapmoe},
gate retraining~\cite{pregatedmoe}, learned predictors~\cite{promoe,sidamoe,diffmoe,preattn},
activation-pattern retrieval~\cite{moeinfinity,finemoe}, training-free
activation correlations~\cite{stmoe}, or misprediction correction~\cite{expertflow}.
Prefetch depth follows fixed budgets~\cite{fate,diffmoe}, cumulative
probability thresholds~\cite{finemoe}, or cache-dependent stopping
rules~\cite{adapmoe,moeapex}.
vLLM~\cite{vllmoffload} prefetches parameters at layer granularity.
\sys ranks candidates by batch-wide votes and confidence,
prefetches top-ranked nonresident ones, and adapts depth online
to measured overlap and transfer times.

Expert caches use shared pools~\cite{moeinfinity,llamacpp}, per-layer allocation
adjusted online~\cite{expertflow} or based on profiles~\cite{adapmoe,fate},
or tiered hierarchies~\cite{diffmoe}; some pin active experts within a step or bypass large
batches~\cite{moeinfinity,llamacpp,mixtraloffloading}.
Beyond classical history-based policies~\cite{lruk,lrfu,arc,tinylfu,sieve,lecar},
MoE caches use routing history~\cite{moecore}, reuse estimates from
retrieved activation maps~\cite{moeinfinity,finemoe}, staleness~\cite{specmd},
or transfer cost~\cite{moeapex}.
\sys decouples fetching from retention so over-capacity misses can bypass the
cache, combining decayed history with next-step forecasts.

\para{Weight compression and approximate inference.}
DFloat11~\cite{dfloat11}, ZipNN~\cite{zipnn}, and Unweight~\cite{unweight} entropy-code weight
exponents, while ZipServ~\cite{zipserv} fuses decompression with GEMM.
ZipMoE~\cite{zipmoe} decompresses expert exponents on CPUs in unified-memory
devices, while FluxMoE~\cite{fluxmoe} stores losslessly compressed experts
on the GPU but transfers uncompressed weights from the host.
Approximate approaches use quantization~\cite{moeapex,hobbit,fate},
lossy compression~\cite{floe}, or expert substitution~\cite{smoe,buddymoe,moecore}
and omission~\cite{adapmoe}.
Others alter routing~\cite{remoe} or commit to predicted
experts~\cite{commitmoe}.
\sys pipelines compressed PCIe transfers with GPU decompression while
preserving exact weights and routing.

\para{CPU--GPU hybrid inference.}
PowerInfer~\cite{powerinfer} partitions dense-model neurons, whereas
Fiddler~\cite{fiddler}, KTransformers~\cite{ktransformers},
HybriMoE~\cite{hybrimoe}, and Weaver~\cite{weaver} split expert execution
between CPU and GPU.
MoNDE~\cite{monde} uses near-data processing units in host memory for cold experts.
MoE-Lightning~\cite{moelightning}, Klotski~\cite{klotski}, and
MoE-Gen~\cite{moegen} pipeline computation and I/O across the memory hierarchy.
\sys executes experts on the GPU and targets PCIe transfer stalls.

\section{Conclusion}
\label{sec:conclusion}
We presented \sys, a lossless MoE offloading system for batched inference on
memory-constrained GPUs.
By coordinating lookahead caching, window-aware prefetching, and compressed
expert transport around their asymmetric interactions, \sys reduces exposed
PCIe transfer time without altering routing decisions or model weights.
Our evaluation across three models and two GPUs shows consistent decode
throughput and TTFT gains over state-of-the-art baselines.

\bibliographystyle{plain}
\bibliography{refs}

\clearpage
\appendix
\setcounter{figure}{0}
\setcounter{table}{0}
\setcounter{equation}{0}
\renewcommand{\thefigure}{A\arabic{figure}}
\renewcommand{\thetable}{A\arabic{table}}
\renewcommand{\theequation}{A\arabic{equation}}
\renewcommand{\theHfigure}{A\arabic{figure}}
\renewcommand{\theHtable}{A\arabic{table}}
\renewcommand{\theHequation}{A\arabic{equation}}
\section{Appendix}

\subsection{CPU--GPU Hybrid Execution}
\label{app:ktransformers}

\para{Setup.}
We compare \sys{} with KTransformers~\cite{ktransformers} (v0.7.2) on Qwen3
under the workload and resource limits of \S\ref{sec:eval-setup}, giving both
systems 32 GPU-resident experts per layer and using KTransformers' native
layerwise GPU prefill and dynamic expert updates.
To keep the comparison lossless, KTransformers uses BF16 weights and KV cache
with exact top-8 routing. Both systems reach similar peak GPU memory of
about 21\,GB.
Because hybrid execution depends on the host CPU, we run KTransformers on
both the AVX2-based EPYC 7742 host and a Xeon Gold 6430 host with AMX and
AVX-512; \sys{} runs only on the EPYC host.

\begin{table}[htb]
  \centering
  \footnotesize
  \setlength{\tabcolsep}{3.5pt}
  \caption{End-to-end Qwen3 performance on the RTX 4090D with 32 GPU-resident
  experts per layer. \sys{} runs on EPYC and KTransformers (KT) on both EPYC
  and Xeon.}
  \label{tab:app-kt-e2e}
  \vspace{3pt}
  \begin{tabular*}{\columnwidth}{@{\extracolsep{\fill}}r rr rr rr@{}}
    \toprule
    & \multicolumn{2}{c}{\sys{}}
    & \multicolumn{2}{c}{KT EPYC}
    & \multicolumn{2}{c@{}}{KT Xeon} \\
    \cmidrule(lr){2-3}\cmidrule(lr){4-5}\cmidrule(l){6-7}
    $B$ & TPS & TTFT\,(s) & TPS & TTFT\,(s) & TPS & TTFT\,(s) \\
    \midrule
     1 & \textbf{33.61} & \textbf{0.699} &  9.54 & 4.066 &  8.51 & 3.071 \\
     4 & \textbf{28.18} & \textbf{1.148} & 12.44 & 4.349 & 20.44 & 3.232 \\
     8 & \textbf{29.30} & \textbf{1.281} & 14.27 & 4.698 & 25.11 & 3.445 \\
    16 & \textbf{31.67} & \textbf{1.436} & 16.31 & 5.436 & 29.97 & 3.984 \\
    32 & \textbf{41.36} & \textbf{1.678} & 18.95 & 6.816 & 34.68 & 4.877 \\
    \bottomrule
  \end{tabular*}
\end{table}

\para{Results.}
\sys{} achieves higher decode TPS than KTransformers at every batch size on
both hosts, 1.94--3.52$\times$ on EPYC and 1.06--3.95$\times$ on Xeon, and
62.8--82.8\% lower TTFT (Table~\ref{tab:app-kt-e2e}).
Hybrid decode depends strongly on the host CPU: moving KTransformers from
EPYC to Xeon raises its TPS by 1.64--1.84$\times$ at $B{\ge}4$, owing to
AVX-512 BF16 execution and higher DDR5 bandwidth.
Even on Xeon, \sys{}'s lead narrows only to 1.06$\times$ at $B{=}16$ and
widens again to 1.19$\times$ at $B{=}32$, consistent with GPU compute
scaling better with batch size than CPU memory bandwidth.
Raising KTransformers' GPU prefill threshold so that small batches prefill on
the Xeon CPU with AMX lowers its $B{=}1$ TTFT to 0.665\,s, slightly below
\sys{}'s 0.699\,s, but skips dynamic expert updates and cuts its decode TPS
by 23.7\% at $B{=}4$.

\subsection{Compression and Prefetch Depth}
\label{app:prefetch-depth}

On Qwen3, compression shifts the best fixed prefetch depth from two to
three (\S\ref{sec:eval-prefetch}). To explain this shift, we vary the
prefetch limit from zero to four nonresident experts per layer, using
\ladl with 32 cache slots per layer in both weight formats. Each
configuration generates 64 tokens per request for eight ShareGPT batches
of four 256-token prompts on the RTX~4090D. CUDA events measure how
long each FFN waits for weights after route verification.

\begin{table}[htb]
  \centering
  \footnotesize
  \setlength{\tabcolsep}{2pt}
  \caption{Change in FFN wait per layer ($\mu$s) with one more prefetch.
  Intervals are paired 95\% bootstrap CIs over the eight batches, each
  averaged over three independent runs.}
  \label{tab:app-prefetch-depth}
  \vspace{3pt}
  \begin{tabular*}{\columnwidth}{@{\extracolsep{\fill}}llrrrr@{}}
    \toprule
    & & \multicolumn{3}{c}{\warp prediction} & GPU measurement \\
    \cmidrule(lr){3-5}\cmidrule(l){6-6}
    Weights & Depth & Overrun & Saving & Net & Net [95\% CI] \\
    \midrule
    BF16  & $2\to3$ & 350.17 & 307.42 & $+42.8$  & $+53.1\;[33.1,75.4]$ \\
    \lcet & $2\to3$ & 104.94 & 219.43 & $-114.5$ & $-40.6\;[-73.2,-8.7]$ \\
    \addlinespace[2pt]
    BF16  & $3\to4$ & 325.10 & 269.83 & $+55.3$  & $+78.6\;[62.4,97.0]$ \\
    \lcet & $3\to4$ & 228.98 & 194.35 & $+34.6$  & $+51.3\;[38.1,66.6]$ \\
    \bottomrule
  \end{tabular*}
\end{table}

For each additional prefetch, \warp estimates the extra transfer time
beyond the overlap window and subtracts the expected saving in on-demand
transfer time (Eq.~\ref{eq:depth-cost}). Raising the limit from two to
three reduces on-demand transfers from 5.68 to 4.93 experts per layer
in both formats. With uncompressed BF16, the third prefetch adds more
time beyond the window than it saves. With \lcet, more of the third
transfer overlaps computation. The FFN wait falls by 40.6\,$\mu$s on
average, less than the 114.5\,$\mu$s that \warp predicts
(Table~\ref{tab:app-prefetch-depth}). A fourth prefetch increases the
measured wait in both formats.

\para{Condition for super-multiplicative speedup.}
Because the overlap window $W$ spans one MoE layer's computation
(\S\ref{sec:warp}), per-layer latency is approximately
$W + T_{\mathrm{exp}}$, giving $W + |A\setminus R|\,T_e^{\mathrm{raw}}$ for
Base and $W + |A\setminus R|\,T_e^{\mathrm{lcet}}$ for \lcet alone
(Eq.~\ref{eq:budget}).
When \warp fills the window ($|P|\,T_e \approx W$) with mean candidate
precisions $\bar{p}_{\mathrm{raw}}$ and $\bar{p}_{\mathrm{lcet}}$, it hides
$\bar{p}_{\mathrm{raw}}\,W$ under raw weights and $\bar{p}_{\mathrm{lcet}}\,W$
under \lcet, reducing layer latency by fractions
\begin{equation}
  \frac{\bar{p}_{\mathrm{raw}}\,W}{W + |A\setminus R|\,T_e^{\mathrm{raw}}}
  \quad\text{and}\quad
  \frac{\bar{p}_{\mathrm{lcet}}\,W}{W + |A\setminus R|\,T_e^{\mathrm{lcet}}},
  \label{eq:super-mult}
\end{equation}
respectively.
Under this approximation, \warp{}+\lcet exceeds the product of their
standalone speedups exactly when \warp's fractional reduction over \lcet
exceeds its reduction over Base, i.e.,
$\bar{p}_{\mathrm{lcet}}/\bar{p}_{\mathrm{raw}} >
(W + |A\setminus R|\,T_e^{\mathrm{lcet}})/(W + |A\setminus R|\,T_e^{\mathrm{raw}})$.
Because $T_e^{\mathrm{lcet}} < T_e^{\mathrm{raw}}$, the right-hand side is
below one (about $0.75$ on Qwen3 at $B=4$), so adapting depth to pack more
compressed experts into $W$ yields super-multiplicative speedup when enough
accurate uncached candidates remain.
By contrast, when prefetch depth $D \le W/T_e^{\mathrm{raw}}$ does not
increase under \lcet, the same $D$ experts are prefetched in both formats:
hidden time scales down with $T_e$ while $W$ does not, so the hidden fraction
shrinks and the combined speedup becomes sub-multiplicative.

\subsection{Predictor Training and Cost}
\label{app:predictor}

\para{Training data.}
As the model generates responses to prompts, we record each MoE router's
input vector and output logits at every decoding step. For cross-layer prediction,
we pair a router input with the next MoE layer's router output at the same
step. For cross-step prediction, we pair it with the set of experts selected
by the same layer at the next step of the sequence. For our end-to-end
experiments with Qwen3 and Mixtral, we use 64 ShareGPT sequences per model
for predictor training and 16 each for validation and testing. With 255 decoding steps per
sequence, each cross-layer head has 16,320 training and 4,080 test
examples, and each cross-step head has 16,256 training and 4,064 test
examples.

\para{Training objectives.}
The cross-layer head predicts routing at the next MoE layer in the same
step. Switch uses cross-entropy against the expert selected by the router.
Qwen3 and Mixtral minimize $T^2 D_{\mathrm{KL}}(p_T \| \hat p_T)$,
where $p_T$ and $\hat p_T$ are the router and predictor distributions at
temperature $T$ (2 for Qwen3, 1 for Mixtral).
The cross-step head predicts which experts the same layer will activate
at the next step, using binary cross-entropy averaged over valid
step--expert pairs. We train the cross-step heads with AdamW (learning rate
$10^{-3}$, weight decay $10^{-2}$) with validation-based early
stopping.

We evaluate two training strategies for the predictor on all three models.
Joint training optimizes the shared projection and both heads together using
a combined loss. Two-stage training first fits the cross-layer predictor,
then freezes it while training the cross-step head.
On Mixtral, joint training improves cross-step
top-2 coverage by 7.23 percentage points and reduces cross-layer top-2
coverage by 3.00 points relative to two-stage training.
Despite this trade-off, expert-weight traffic differs by only 0.26\%
between the two strategies.

\para{Training and inference cost.}
Using the collected router traces, we trained and exported all 32 Mixtral
predictors in 94 seconds on a single RTX~4090D. We timed the predictor's
BF16 GEMMs and ReLU operations in isolation across all decoder MoE layers,
taking the median per-step time over seven trials of 100 steps each.
Across the three models, these kernels took 0.261--1.041\,ms per step,
equivalent to 0.13--2.04\% of mean decoding step time
(Table~\ref{tab:app-predictor}).

\begin{table}[htb]
  \centering
  \footnotesize
  \setlength{\tabcolsep}{3pt}
  \caption{Expert predictor size and latency per decoding step.}
  \label{tab:app-predictor}
  \vspace{3pt}
  \begin{tabular*}{\columnwidth}{@{\extracolsep{\fill}}lrrr@{}}
    \toprule
    & Switch & Qwen3 & Mixtral \\
    \midrule
    Input width & 1,024 & 2,048 & 4,096 \\
    Hidden width & 512 & 512 & 512 \\
    Output width per head & 128 & 128 & 8 \\
    Decoder MoE layers & 12 & 48 & 32 \\
    Predictor parameters & 7.8M & 56.6M & 67.4M \\
    \midrule
    Batch size / cache slots per layer & 16 / 16 & 8 / 16 & 1 / 1 \\
    Isolated forward (ms/step) & 0.261 & 1.041 & 0.639 \\
    Full decoding step (ms) & 12.79 & 398.6 & 485.2 \\
    Forward / full step (\%) & 2.04 & 0.26 & 0.13 \\
    \bottomrule
  \end{tabular*}
\end{table}

\begin{figure}[htb]
  \centering
  \includegraphics[width=\columnwidth]{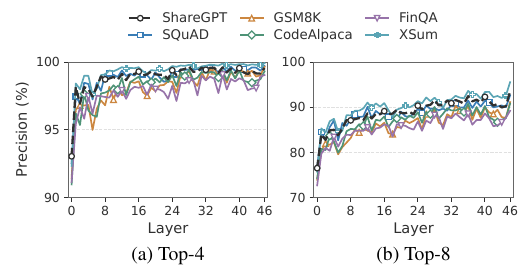}\par\nointerlineskip
  \caption{Cross-dataset generalization of a ShareGPT-trained predictor on Qwen3 for (a) Top-4 and (b) all 8 predicted experts.}
  \label{fig:xlayer-generalization}
\end{figure}

\para{Cross-dataset prediction generalization.}
Averaged across layers, the Qwen3 cross-layer predictor trained on ShareGPT achieves 98.9\% precision on ShareGPT for its four highest-ranked experts and 88.8\% for all eight (Figure~\ref{fig:xlayer-generalization}). Without retraining, precision remains 97.8--99.3\% for the top four and 85.4--90.1\% for all eight across five unseen datasets (SQuAD, GSM8K, CodeAlpaca, FinQA, and XSum). Higher precision at the top ranks directly benefits \warp when the overlap window permits only a small prefetch depth.

\subsection{Sensitivity to \ladl Hyperparameters}
\label{app:cache-sens}

We replay Qwen3 routes and next-step forecasts for 16 held-out ShareGPT
prompts at the six $(B,C)$ settings in Table~\ref{tab:ladl-od}, starting
each batch with an empty cache.

\begin{figure}[htb]
  \centering
  \includegraphics[width=\columnwidth]{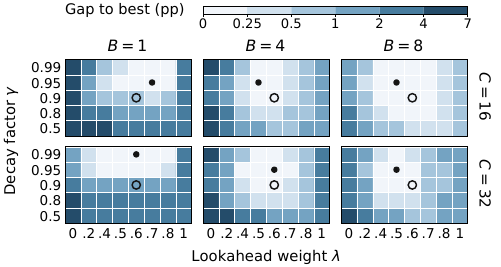}
  \caption{Sensitivity of \ladl cache hit rate to $\gamma$ and $\lambda$ at
  $\beta=10$. Color shows the gap to the best setting ($\bullet$) in
  percentage points. The open circle ($\circ$) marks the default.}
  \label{fig:ladl-sensitivity}
\end{figure}

At batch sizes 4 and 8, tuning the decay and lookahead weights improves
the cache hit rate by at most 0.25 percentage points over the defaults
$(\gamma,\lambda)=(0.9,0.6)$ (Figure~\ref{fig:ladl-sensitivity}).
The largest gain occurs at $B=1$, $C=32$, where slower decay
($\gamma=0.99$) alone raises the cache hit rate from 83.31\% to 84.53\%.
At $\gamma=0.9$, moving the lookahead weight from 0.6 to 0.5 or 0.7
changes the cache hit rate by less than 0.35 points in every setting.

Weighting prefill activations helps most at the start of decoding.
With $\gamma$ and $\lambda$ at their defaults, raising $\beta$ from
0 to 10 improves the cache hit rate by 1.27--8.29 percentage points
over the first 16 steps and by 0.08--0.56 points over all 255.
Across the full decode, cache hit rates for $\beta\in\{5,10,20\}$
differ by at most 0.06 points in each setting.

\subsection{Throughput Across Datasets}
\label{app:more-datasets}

We evaluate \sys{} on WildChat~\cite{zhao2024wildchat} and
XSum~\cite{narayan2018xsum} on the RTX~4090D,
reusing the ShareGPT-trained predictors (Appendix~\ref{app:predictor})
without retraining. We compare against llama.cpp under the cache budgets
and 256/256-token setup of \S\ref{sec:eval-setup}. Table~\ref{tab:app-datasets} reports
\sys{}'s decode throughput and speedups backing Figure~\ref{fig:generalization}(a) (with ShareGPT from Figure~\ref{fig:e2e}).

\begin{table}[htb]
  \centering
  \footnotesize
  \setlength{\tabcolsep}{2.0pt}
  \caption{\sys{} decoding throughput (TPS) and speedup over llama.cpp across
  datasets on the RTX~4090D, using ShareGPT-trained predictors without
  retraining.}
  \label{tab:app-datasets}
  \vspace{3pt}
  \begin{tabular*}{\columnwidth}{@{\extracolsep{\fill}}lrrrr@{}}
    \toprule
    Model & $B$ & ShareGPT & WildChat & XSum \\
    \midrule
    Qwen3   &  1 & 33.61 (1.52$\times$) & 30.49 (1.45$\times$) & 34.64 (1.33$\times$) \\
            &  8 & 29.30 (2.82$\times$) & 25.90 (2.82$\times$) & 47.88 (2.79$\times$) \\
            & 32 & 41.36 (2.15$\times$) & 39.34 (2.10$\times$) & 70.95 (2.28$\times$) \\
    \addlinespace[2pt]
    Mixtral &  1 &  1.97 (1.73$\times$) &  2.55 (2.23$\times$) &  2.34 (2.02$\times$) \\
            &  8 &  4.47 (1.66$\times$) &  3.96 (1.52$\times$) &  4.85 (1.70$\times$) \\
            & 32 & 15.29 (1.64$\times$) & 15.31 (1.64$\times$) & 15.57 (1.69$\times$) \\
    \bottomrule
  \end{tabular*}
\end{table}

Across the two additional datasets, \sys{} delivers 1.33--2.82$\times$
llama.cpp's decode throughput on Qwen3 and 1.52--2.23$\times$ on Mixtral,
closely tracking its ShareGPT speedups at every batch size.
At $B{=}8$ on Qwen3 and $B{=}32$ on Mixtral, the speedup stays within
2.79--2.82$\times$ and 1.64--1.69$\times$ across all three datasets,
showing that \sys{}'s ShareGPT-trained predictors and offloading policies
generalize across domains without retraining.
Throughput reaches 70.95\,TPS on Qwen3 and
15.57\,TPS on Mixtral at $B{=}32$ on XSum, while TTFT drops by
30.6--86.9\% on Qwen3 and 11.3--85.7\% on Mixtral.

\subsection{Long-Horizon Decoding Stability}
\label{app:long-horizon}

We compare \sys{} and llama.cpp on Qwen3 at 256, 1,024, and 2,048 output
tokens. At $B \in \{1,8\}$, we draw a fresh batch of 256-token prompts
from the WildChat pool in Appendix~\ref{app:more-datasets} and reuse it
across all three output lengths. Both systems have 32 cache slots per layer
on the RTX~4090D, and \sys{} uses its ShareGPT-trained predictor.
We average three runs per configuration. Within each engine, shorter
outputs match the prefixes of the longest run. At $B{=}1$, the two
engines also agree on all 2,048 output tokens.

\begin{table}[t]
  \centering
  \footnotesize
  \setlength{\tabcolsep}{1.8pt}
  \caption[Qwen3 decode performance as output length increases.]{Qwen3 decode performance as output length increases.
    Expert traffic is measured in MB transferred over PCIe per decoded token.}
  \label{tab:app-long-horizon}
  \vspace{3pt}
  \begin{tabular*}{\columnwidth}{@{\extracolsep{\fill}}rrrrrrr@{}}
    \toprule
    & & \multicolumn{2}{c}{Decode TPS} & & \multicolumn{2}{c}{Expert traffic} \\
    \cmidrule(lr){3-4}\cmidrule(l){6-7}
    $B$ & Output tokens & \sys{} & llama.cpp & Speedup & \sys{} & llama.cpp \\
    \midrule
    1 &   256 & 29.84 & 20.06 & 1.49$\times$ & 566 &   877 \\
      & 1,024 & 31.25 & 21.70 & 1.44$\times$ & 517 &   783 \\
      & 2,048 & 32.85 & 23.70 & 1.39$\times$ & 463 &   681 \\
    \addlinespace[2pt]
    8 &   256 & 26.09 &  9.24 & 2.83$\times$ & 886 & 2,558 \\
      & 1,024 & 26.35 &  9.29 & 2.84$\times$ & 880 & 2,534 \\
      & 2,048 & 26.49 &  9.36 & 2.83$\times$ & 873 & 2,505 \\
    \bottomrule
  \end{tabular*}
\end{table}

\begin{figure}[htb]
  \centering
  \includegraphics[width=\columnwidth]{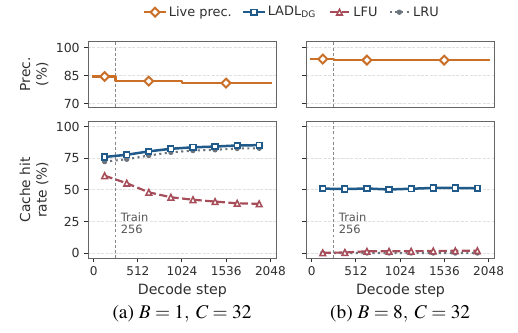}\par\nointerlineskip
  \caption[Staged prediction precision and replay cache hit rates during Qwen3 decoding.]{Staged prediction precision (top) and replay cache hit rates (bottom) over
    2,047 decode steps. Live precision is the fraction of staged experts subsequently
    requested, differenced across steps 1--255, 256--1,023, and
    1,024--2,047. Replay curves report cache
    hit rates on recorded routes per 256-step window (255 in the last).
    The dashed line marks the 256-token training length.}
  \label{fig:long-horizon}
\end{figure}

\para{Decode speedups persist through 2,048 output tokens.}
At $B{=}8$, \sys{} sustains 2.83--2.84$\times$ the decode throughput of
llama.cpp and transfers 65.1--65.4\% fewer expert-weight bytes per decoded
token across all three lengths (Table~\ref{tab:app-long-horizon}). The
fraction of staged experts subsequently requested changes little, from
93.7\% in the first interval to 93.1\% in the last
(Figure~\ref{fig:long-horizon}(b)). At $B{=}1$, \sys{} rises from 29.84
to 32.85\,TPS, but llama.cpp improves more, from 20.06 to 23.70\,TPS,
narrowing the speedup from 1.49$\times$ to 1.39$\times$.

\para{LFU retains stale experts during long decodes.}
In replay at $B{=}1$, 96.9\% of the experts in LFU's cache after step
1,024 remain there through step 2,047, even as its cache hit rate falls
from 61.1\% in the first window to 38.9\% in the last
(Figure~\ref{fig:long-horizon}(a)). With decoupled retention and global decayed scoring,
\ladldg retains only 11.3\% of its midpoint residents throughout the same
interval, and its cache hit rate rises from 75.9\% to 85.2\%. At $B{=}8$,
\ladldg maintains a cache hit rate of 50.2--51.4\% across windows, while
LRU stays below 0.01\% (Figure~\ref{fig:long-horizon}(b)).

\end{document}